\documentclass[11pt,a4paper]{article}
\pdfoutput=1
\usepackage{jheppub}
\usepackage{mathtools}
\usepackage[dvipsnames]{xcolor}
\usepackage{microtype}
\usepackage{braket}
\usepackage{tikz}
\usetikzlibrary{decorations.pathmorphing}
\usepackage{graphicx}
\usepackage[compat=1.0.0]{tikz-feynman}
\usetikzlibrary{positioning}
\usepackage{xparse}
\usepackage{chorddiagram}
\usepackage{array}
\usepackage{longtable}
\allowdisplaybreaks[4]

\hypersetup{
  colorlinks=true,
  linkcolor=blue,
  citecolor=blue,
  urlcolor=blue
}

\newcommand{\mc}{\omega}
\newcommand{\Tr}{\mathrm{Tr}}
\newcommand{\Sh}{\mathrm{Sh}}

\newcommand{\DR}[1]{{\color{Magenta} DR: #1}}

\title{Zeros of Higher-Derivative Pion Amplitudes: \\ Hidden in Plane Site}
\author[a]{C\u{a}lin Mihai Ghizdave\c{t},}
\author[a]{Diederik Roest,}
\author[b]{Tonnis ter Veldhuis,}
\author[a]{and Tianzhi Wang}

\affiliation[a]{Van Swinderen Institute for Particle Physics and Gravity, University of Groningen,\\
9747 Groningen, The Netherlands}
\affiliation[b]{Department of Physics and Astronomy, Macalester College,\\
Saint Paul, MN 55105-1899, U.S.A.}

\emailAdd{calin.ghizdavet@gmail.com}
\emailAdd{d.roest@rug.nl}
\emailAdd{terveldhuis@macalester.edu}
\emailAdd{tian.wang@rug.nl}

\abstract{Tree-level partial amplitudes of the nonlinear sigma model vanish on special kinematic loci at arbitrary multiplicity, a phenomenon dubbed Hidden Zeros. While obscured in the conventional approach to amplitudes, as it requires collaboration between Feynman diagrams, a covariant formulation in terms of Maurer-Cartan forms makes these zeros manifest diagram by diagram. In this work, we extend this approach to higher-derivative pion interactions. We show how all higher-order operators built entirely from Maurer-Cartan forms can be represented by chord diagrams, and prove that the connected subset represents operators that are compatible with Hidden Zeros at arbitrary multiplicity. When including covariant derivatives, operators are represented by generalized chord diagrams, and we outline the conditions under which these are Hidden-Zero-compatible at arbitrary multiplicity. Using this chord-based approach, we identify the explicit Hidden-Zero-compatible directions among independent single-trace operators, and find 1 out of 2 at $\mathcal O(p^4)$, 4 out of 7 at $\mathcal O(p^6)$, 17 out of 42 at $\mathcal O(p^8)$ and 155 out of 408 at $\mathcal O(p^{10})$. This underlines how Hidden Zeros define a special property that is only compatible with a subset of soft interactions.}


\begin{document}
\maketitle

\section{Introduction}

The nonlinear sigma model (NLSM) provides the universal low-energy description of Nambu-Goldstone bosons associated with spontaneously broken internal symmetries~\cite{Coleman:1969sm,Callan:1969sn}. It plays a central role in the low-energy dynamics of strong interactions. In particular, in quantum chromodynamics (QCD) with $N$ massless quark flavors, the spontaneous breaking of chiral symmetry gives rise to an NLSM on the coset space $\mathrm{SU}(N)_\mathrm{L}\times \mathrm{SU}(N)_\mathrm{R}/\mathrm{SU}(N)_\mathrm{V}$, describing the pion triplet for $N=2$ and the pseudoscalar meson octet for $N=3$~\cite{Gasser:1983yg,Gasser:1984gg}. Beyond its phenomenological applications, the NLSM has become a particularly useful testing ground for modern scattering-amplitude methods. Its nonlinearly realized symmetries imply the Adler Zero: tree-level scattering amplitudes vanish when the momentum of a single external pion is taken soft~\cite{Adler:1964um,Low:2014nga}. This infrared behavior can be incorporated into on-shell recursion relations, allowing higher-point tree amplitudes to be constructed from lower-point data~\cite{Cheung:2014dqa,Cheung:2015ota}. Further intriguing theoretical insights have emerged from the investigation of double-soft theorems~\cite{Cachazo:2015ksa,Low:2015ogb}, the Bern-Carrasco-Johansson (BCJ) double copy~\cite{Cheung:2016prv,Bern:2019prr,Low:2020ubn,deNeeling:2022tsu}, and the Cachazo-He-Yuan (CHY) formalism~\cite{Cachazo:2014xea,Low:2017mlh}.

A novel class of vanishing structures, known as Hidden Zeros (HZ), has recently been uncovered in tree-level scattering amplitudes~\cite{Arkani-Hamed:2023swr}. To see these, one needs to decompose the amplitudes in terms of partial, or flavor-ordered, amplitudes $\mathcal{A}_n$ associated with fixed cyclic orderings, which reads
\begin{equation}
\label{eq:trace-decomposition}
\mathcal{M}_n=
\sum_{\sigma\in S_{n-1}}
\braket{Q_{a_1} Q_{a_{\sigma(2)}}\cdots Q_{a_{\sigma(n)}}}\mathcal{A}_n\left(1,\sigma(2),\ldots,\sigma(n)\right),
\end{equation}
where $Q_{a_i}$ is the broken generator associated with the flavor of particle $i$, and $\braket{Q_{a_1}\cdots Q_{a_n}}\equiv\Tr(Q_{a_1}\cdots Q_{a_n})$ denotes the flavor trace. The sum runs over all permutations of legs $2,\ldots,n$. HZs were originally identified in the flavor-ordered amplitudes of the $\Tr(\phi^3)$ theory, as well as in the NLSM and Yang-Mills theory. They occur on special loci in kinematic space, defined by the simultaneous vanishing of particular sets of non-planar Mandelstam invariants. 

To illustrate the HZ loci, consider the $n$-point partial amplitude $\mathcal{A}_n(1,2,\ldots,n)$ associated with cyclic ordering $(1,2,\ldots,n)$. Choosing two non-adjacent particles $1$ and $k$, with $3\leq k\leq n-1$, divides the remaining particles into an upper set $U_k=\{2,\ldots,k-1\}$ and a lower set $L_k=\{k+1,\ldots,n\}$:
\begin{equation}
\begin{tikzpicture}[scale=0.8, every node/.style={font=\small}]
  \def\R{1.75}
  \draw[semithick] (0,0) circle (\R);
  \draw[red] (-\R,0) -- (\R,0);
  \fill[red] (180:\R) circle (1.5pt);
  \node[left] at (180:\R) {$1$};
  \fill (140:\R) circle (1.5pt);
  \node[above left] at (140:\R) {$2$};
  \fill (40:\R) circle (1.5pt);
  \node[above right] at (40:\R) {$k-1$};
  \fill (0:\R) circle (1.5pt);
  \node[right] at (0:\R) {$k$};
  \fill (320:\R) circle (1.5pt);
  \node[below right] at (320:\R) {$k+1$};
  \fill (220:\R) circle (1.5pt);
  \node[below left] at (220:\R) {$n$};
  \node[fill=white,inner sep=1pt] at (90:\R) {$\cdots$};
  \node[fill=white,inner sep=1pt] at (270:\R) {$\cdots$};
  \node at (0,0.65) {$U_k$};
  \node at (0,-0.65) {$L_k$};
  \draw[densely dashed] (320:\R) -- (140:\R) -- (220:\R);
  \draw[densely dashed] (320:\R) -- (40:\R) -- (220:\R);
  \draw[densely dashed] (320:\R) -- (90:\R) -- (220:\R);
  \draw[densely dashed] (140:\R) -- (270:\R) -- (40:\R);
\end{tikzpicture}\label{splitting_diagram}
\end{equation}
The corresponding HZ locus is defined by
\begin{equation}
\label{eq:intro-HZ}
s_{ij}=0,\qquad \forall\,i\in U_k,\quad j\in L_k,
\end{equation}
where all external momenta are taken incoming, satisfying $p_i^2=0$ and $\sum_{i=1}^{n}p_i=0$, so that $s_{ij}\equiv(p_i+p_j)^2=2p_i\cdot p_j$. More generally, for any set of external labels $I$, we define $s_I\equiv\left(\sum_{\ell\in I}p_\ell\right)^2$. On this locus, the leading-order tree-level partial amplitude vanishes\footnote{These zeros are also accompanied by nontrivial factorization properties~\cite{Arkani-Hamed:2023swr,Li:2024bwq}.}.

The origin of HZs has been investigated from several complementary perspectives. In the original work~\cite{Arkani-Hamed:2023swr}, these zeros were understood through the combinatorial geometry of causal diamonds in kinematic space. More recently, an alternative interpretation from shuffle factorization of conventional Feynman diagrams was developed in ref.~\cite{Zhou:2026fkg}. In a previous work~\cite{Li:2024bwq} of some of the current authors, we provided a field-theoretic explanation for the NLSM, based on the covariant formulation furnished by the coset construction. The corresponding Maurer-Cartan (MC) form encodes a covariant current and a composite gauge connection. The resulting covariant equations of motion (EoMs) reorganize the tree expansion into effective vertices that make HZs manifest diagram by diagram.

The investigation of HZs raises a natural question about their persistence under higher-derivative deformations of the NLSM. As an effective field theory (EFT), the NLSM admits an infinite tower of symmetry-compatible interactions, organized in a derivative expansion,
\begin{equation}
\label{eq:intro-derivative-expansion}
\mathcal{L}_{\mathrm{NLSM}} = \mathcal{L}_2+\mathcal{L}_4+\mathcal{L}_6+\cdots,
\end{equation}
where $\mathcal{L}_{2r}$ collects interactions of order $\mathcal{O}(p^{2r})$ with $r\in \mathbb{Z}_{>0}$. This is central to chiral perturbation theory (ChPT)~\cite{Weinberg:1978kz,Gasser:1983yg,Gasser:1984gg}, and their systematic classification and on-shell characterization have been studied through EFT operator bases~\cite{Bijnens:2019eze,Dai:2020cpk,Rodina:2021isd,Low:2022iim}, string-inspired corrections~\cite{Carrasco:2016ldy}, soft bootstrap~\cite{Elvang:2018dco}, and BCJ relations~\cite{CarrilloGonzalez:2019fzc,Brown:2023srz}.

While the nonlinearly realized symmetries ensure the Adler Zero for these higher-derivative interactions, they do not, in general, protect the HZs of the leading-order NLSM. Indeed, previous studies of four- and six-point higher-derivative pion amplitudes have shown that imposing HZs places stronger constraints on the allowed interactions than the Adler Zero alone~\cite{Bartsch:2024amu}. We therefore seek general conditions on higher-derivative operators that guarantee the preservation of HZs.

In this work, we use the covariant formulation of ref.~\cite{Li:2024bwq} in terms of the MC current $\mc_\mu^a$ and the covariant derivative $D_\mu$ associated with the composite connection $A_\mu^\alpha$. We consider single-trace operators schematically of the form $D^m\mc^n$, where $m$ counts covariant derivatives and $n$ counts MC currents, with $m+n=2r$. The derivatives may be distributed among the currents within each trace\footnote{Unlike the full ChPT, we work in the chiral limit without external sources and restrict our attention to single-trace contributions with Lorentz indices contracted pairwise using merely the spacetime metric. Thus, we exclude explicit symmetry-breaking terms, multi-trace operators, and the odd-intrinsic-parity sector. The latter includes the Wess-Zumino-Witten functional, which reproduces the chiral flavor anomaly in ChPT~\cite{Wess:1971yu,Witten:1983tw}.}.

Intriguingly, this construction allows for a natural combinatorial interpretation in terms of chord diagrams. In the simplest pure MC current case $m=0$, each $\omega^a_\mu$ current carries a single Lorentz index, and pairwise contractions correspond precisely to perfect matchings of points arranged on a circle according to their trace ordering\footnote{Perfect matchings have appeared in several amplitude constructions, notably in Pfaffian representations of scattering equations and their cosmological extensions~\cite{Armstrong:2022csc}, while related sums over pairings can be organized into Hafnians, as recently exploited in photon EFT amplitudes~\cite{Bispo:2026yyj}.}. We represent these matchings by chord diagrams. We show that the preservation of HZs can be characterized directly by the crossing structure of chord diagrams: we call the matching {\it connected} if the chords form a single connected web, and do not consist of two or more disconnected pieces. We show that connectedness is sufficient for the preservation of all types of HZs at arbitrary tree multiplicity and to all orders in the corresponding Wilson coefficients.

The introduction of explicit covariant derivatives enriches this graphic picture. Operators of the form $D^m\mc^n$ can be represented by generalized chord diagrams, while the preservation of HZs introduces additional requirements. Our analysis identifies two distinct classes of HZ-compatible interactions: those that preserve all types of HZs at arbitrary multiplicity without further modification, and those that require suitable compensating operators to restore the vanishing conditions order by order in the corresponding Wilson coefficient $C_\Gamma$\footnote{When the deformed Lagrangian is linear in $C_\Gamma$, the power of $C_\Gamma$ counts the number of higher-derivative vertices in a tree diagram. With nonlinear compensating interactions, each vertex contributes its own power of $C_\Gamma$, and the total order is the sum of these powers.}. For the former class, the criterion we investigate is that the corresponding generalized chord diagram be \emph{saturated} and contain no contractions between cyclically adjacent current insertions. By saturated, we mean that the addition of an arbitrary non-adjacent auxiliary chord properly crosses at least one of the already existing chords. For the latter class, HZ compatibility at linear order can be achieved by adding operators with fewer covariant derivatives and more MC currents, with suitably tuned relative coefficients. Extending this cancellation to higher orders, when possible, requires further compensating interactions, potentially organized into an infinite hierarchy.

The remainder of this paper is organized as follows. In section~\ref{sec:LO}, we begin by revisiting the covariant formulation of the leading-order NLSM and establishing an alternative vertex-by-vertex proof of all types of HZs at arbitrary multiplicity. In section~\ref{sec:omega^n}, we turn to higher-derivative interactions involving only $\omega^n$, developing their description in terms of chord diagrams and deriving a combinatorial criterion for the preservation of HZs. In section~\ref{sec:D^m omega^n}, we extend the analysis to operators containing explicit covariant derivatives, using generalized chord diagrams to identify HZ-compatible interactions and investigate the role of compensating operators. In section \ref{sec:p8}, we count independent HZ-compatible operators up to  $\mathcal{O}(p^{10})$. Section \ref{sec:discussion} summarizes the results and open questions. Finally, in appendix \ref{app:A} we provide the explicit derivation for the EoMs for a generic $\mc^n$ deformation, while in appendix \ref{sec:contact-amplitudes}, we collect the independent operators, their associated (generalized) chord diagrams, lowest-multiplicity contact amplitudes and HZ compatibility through $\mathcal{O}(p^8)$, as well as representatives of the HZ-compatible directions at $\mathcal{O}(p^{10})$.

\section{Tree-level amplitudes at two derivatives}
\label{sec:LO}

\subsection{Covariant building blocks and flavor structure}

We begin by recalling the covariant formulation of the leading-order (two-derivative) NLSM on the chiral symmetry breaking coset space $G/H=\mathrm{U}(N)_\text{L}\times\mathrm{U}(N)_\text{R}/\mathrm{U}(N)_\text{V}$. The pion fields $\pi^a$ are encoded in an arbitrary coset representative $U(\pi)$, whose Maurer-Cartan (MC) form decomposes into broken and unbroken components,
\begin{equation}
\label{eq:mc-form}
    -\mathrm{i}U^{-1}\partial_\mu U=\mc_\mu^a Q_a+A_\mu^\alpha Q_{\alpha}.
\end{equation}
The generators are normalized as $\Tr(Q_AQ_B)=\delta_{AB}$ and $[Q_A,Q_B]=\mathrm{i}f_{AB}^CQ_C$, where capital indices run over both broken and unbroken generators, and $f^C_{AB}$ represent the relevant structure constants of $G$. The broken component $\mc_\mu^a$ transforms covariantly under $G$, while $A_\mu^\alpha$ is the composite $H$-valued connection. We define the covariant derivative and the field strength, respectively,
\begin{equation}
    (D_\mu X)^a\equiv\partial_\mu X^a-f_{\alpha b}^a A_\mu^\alpha X^b,\qquad
    F^{\alpha}_{\mu\nu}\equiv \partial_\mu A^\alpha_\nu-\partial_\nu A^\alpha_\mu-f^\alpha_{\beta\gamma}A^\beta_\mu A^\gamma_\nu.
\end{equation}
The MC structure equations of the chiral coset read
\begin{equation}
\label{eq:mc-equation}
	D_\mu \mc^a_\nu - D_\nu \mc^a_\mu = 0, \qquad F^\alpha_{\mu \nu} = f^\alpha_{ab} \mc^a_\mu \mc^b_\nu.
\end{equation}
These geometric identities imply the following second-order relations~\cite{Brauner:2025rzv}:
\begin{align}
    &\label{eq:eom}
    (\mathcal{E}_{\mc})^a_\mu\equiv D^2\mc^a_\mu+f^a_{\alpha b}f^\alpha_{cd}
    \mc^b_\nu\mc^{c\nu}\mc^d_\mu
    =D_\mu \left(D_\nu\mc^{a\nu}\right).
    \\
    &\label{eq:gluon-eom}
    (\mathcal{E}_{A})^{\alpha}_\mu\equiv
    D^\rho F^{\alpha}_{\rho\mu}+f^\alpha_{ab}
    \left(D_\mu\mc^{a}_\rho\right)
    \mc^{b\rho}=f^\alpha_{ab}
    \left(D^\rho\mc^{a}_\rho\right)
    \mc^{b}_\mu \,,
\end{align}
for both (broken and unbroken) components of the MC form.

At two derivatives, the single-trace kinetic term is fixed up to an overall normalization, which we choose as
\begin{equation}
\label{eq:leading-lagrangian}
    \mathcal{L}_2=\frac{1}{2}\mc_\mu^a\mc^{a\mu}.
\end{equation}
To derive the EoM, we consider infinitesimal variations of the coset representative. Writing $-\mathrm{i}U^{-1}\delta U=\epsilon^a Q_a+\lambda^\alpha Q_\alpha$, and working modulo a local $H$ transformation, the induced variations of the MC components are
\begin{equation}
\label{eq:mc-variations}
\delta\mc_\mu^a=D_\mu\epsilon^a,\qquad \delta A_\mu^\alpha=f^\alpha_{ab}\epsilon^a\mc_\mu^b.
\end{equation}
For the leading-order Lagrangian, $\delta\mathcal L_2=\mc^{a\mu}D_\mu\epsilon^a$, which, upon integration by parts, yields
\begin{equation}
D_\mu\mc^{a\mu}=0.
\label{eq:leading-eom}
\end{equation}
The right-hand side of eq.~\eqref{eq:eom} therefore explicitly refers to the dynamics: it is the covariant derivative of the primary EoM~\eqref{eq:leading-eom}. It vanishes for the two-derivative theory, while higher-derivative operators will generate a non-vanishing contribution. Together with the second-order equation for the composite gluon~\eqref{eq:gluon-eom}, it constitutes the backbone of our approach to the tree-level amplitudes of the NLSM.

Tree-level pion amplitudes can be computed iteratively from these classical EoMs via Berends-Giele recursion~\cite{Berends:1987me}. It will be advantageous to decompose the flavor factors generated by these recursive equations in a trace basis. Throughout this work, we restrict to the single-trace $\mathrm{U}(N)$ sector\footnote{The restriction to $\mathrm{U}(N)$ is convenient for the single-trace formulation. Let $t^r$ ($r=1,\ldots,N^2$) be an orthonormal basis of fundamental flavor matrices satisfying $\operatorname{tr}(t^rt^s)=\delta^{rs}$ and $\sum_r(t^r)_{ij}(t^r)_{kl}=\delta_{il}\delta_{jk}$. The broken and unbroken generators of $G$ are represented by $Q_a=\operatorname{diag}(t^a,-t^a)/\sqrt{2}$ and $Q_\alpha=\operatorname{diag}(t^\alpha,t^\alpha)/\sqrt{2}$, where $a$ and $\alpha$ label two copies of the same fundamental basis. With $\Tr$ denoting the trace in this $2N$-dimensional representation, $\Tr(Q_AQ_B)=\delta_{AB}$ and the complete set $Q_A$ satisfies
\begin{equation}\nonumber
\sum_A(Q_A)_{IJ}(Q_A)_{KL}=(P_L)_{IL}(P_L)_{KJ}+(P_R)_{IL}(P_R)_{KJ},
\end{equation}
where $P_L=\operatorname{diag}(I_N,0)$ and $P_R=\operatorname{diag}(0,I_N)$. Consequently, $\sum_A\Tr(XQ_A)\Tr(Q_AY)=\Tr(XY)$ for block-diagonal matrices $X,Y$, while contractions through broken or unbroken internal indices use the corresponding sector separately. For $\mathrm{SU}(N)$, the fundamental completeness relation contains an additional $-N^{-1}\delta_{ij}\delta_{kl}$ term, which can generate multi-trace structures for higher-derivative interactions; such operators lie outside the sector considered here. We furthermore work throughout with partial amplitudes associated with a fixed cyclic single-trace ordering. The corresponding flavor-ordered tree-level Feynman rules are planar with respect to this ordering: each vertex preserves the cyclic order, and every internal propagator separates the external legs into two consecutive subsets.} and henceforth work with the fixed-order partial amplitude $\mathcal{A}_n(1,2,\ldots,n)$. The full amplitude is recovered by summing over the corresponding orderings, as in eq.~\eqref{eq:trace-decomposition}.

To facilitate the computation of this fixed-order partial amplitude, we expand the two second-order equations iteratively in the Lorenz gauge $\partial \cdot A^{\alpha}=0$ and project each interaction onto a chosen single-trace ordering:
\begin{align}
&\begin{aligned}
    \Box\mc_\mu^{a_1}=&\braket{1234}\left[-\mc_\mu^{a_2}\left(\mc^{a_3}\cdot\mc^{a_4}\right)+\mc_\mu^{a_3}\left(\mc^{a_2}\cdot\mc^{a_4}\right)+(2\leftrightarrow4)\right]
    \\
    &-2\mathrm{i}\left(\braket{1\alpha2}-\braket{12\alpha}\right)A_\nu^\alpha\partial^\nu\mc_\mu^{a_2}\\
    &+\left(\braket{1\alpha\beta2}-2\braket{1\alpha2\beta}+\braket{12\alpha\beta}\right)A_\nu^\alpha A^{\beta\nu}\mc_\mu^{a_2},
\end{aligned}\label{eq:omega-expanded}\\
&\begin{aligned}
    \Box A_\mu^\alpha=&-\mathrm{i}\braket{\alpha23}\left(\mc^{a_2\nu}\partial_\mu\mc_\nu^{a_3}-\mc^{a_3\nu}\partial_\mu\mc_\nu^{a_2}\right)\\
    &-\mathrm{i}\braket{\alpha\beta\gamma}\left[2A_\nu^\beta\partial^\nu A_\mu^\gamma-A_\nu^\beta\partial_\mu A^{\gamma\nu}-(\beta\leftrightarrow\gamma)\right]\\
    &+\braket{\alpha\beta\gamma\delta}\left[A_\mu^\beta
    (A^\gamma\cdot A^\delta)-A_\mu^\gamma(A^\beta\cdot A^\delta)+(\beta\leftrightarrow\delta)\right]\\
    &+\left(2\braket{\alpha2\beta3}-\braket{\alpha23\beta}-\braket{\alpha\beta23}\right)A_\mu^\beta\left(\mc^{a_2}\cdot\mc^{a_3}\right).
\end{aligned}\label{eq:A-expanded}
\end{align}
Here, $(i\leftrightarrow j)$ denotes the simultaneous exchange of the indicated labels in all preceding terms within the same square bracket. $\braket{12\cdots n}\equiv\Tr(Q_{a_1}Q_{a_2}\cdots Q_{a_n})$, and the same shorthand will be used for mixed broken and unbroken indices, for example $\braket{1\alpha2}\equiv\Tr(Q_{a_1}Q_\alpha Q_{a_2})$. The numerical pion labels specify a fixed local ordering, while all inequivalent placements of the internal unbroken indices compatible with that ordering are retained explicitly. Terms with a different ordering of the pion labels belong to the corresponding permuted partial amplitudes.

\subsection{The splittings of partial amplitudes}

Turning to Berends-Giele recursion, any contribution to the one-point function of $\mc_\mu^a$ can be represented by a tree graph, with one external $\mc$ leg chosen as the root and all remaining external $\mc$ legs as leaves. The composite field $A_\mu^\alpha$ has no asymptotic one-pion state and occurs only on internal lines. The external $\mc$ legs are dressed with the root and leaf polarizations~\cite{Cheung:2021zvb}
\begin{equation}
    \epsilon^\mu_{\mathrm{root}}(p)
    =-\mathrm{i}\frac{q^\mu}{q\cdot p},
    \qquad
    \epsilon^\mu_{\mathrm{leaf}}(p)
    =\mathrm{i}p^\mu,
    \label{eq:polarization}
\end{equation}
where the auxiliary vector $q^\mu$ drops out of the on-shell amplitude after the Lehmann-Symanzik-Zimmermann (LSZ) reduction.

The root-leaf formulation admits a useful decomposition of the partial amplitude. Owing to eq.~\eqref{eq:polarization}, the numerator of each diagram is linear in $q\cdot p_i$ with $i=2,\ldots,n$. At generic kinematics where the $n-1$ leaf momenta are linearly independent,
$q$-independence of the partial amplitude requires the coefficients
of all $q\cdot p_i$ terms to agree. Their sum is therefore proportional to
$q\cdot(p_2+\cdots+p_n)=-q\cdot p_1$, cancelling the denominator in the root polarization. Consequently, the contributions proportional to any fixed $q\cdot p_k$ furnish an individual representation of the same partial amplitude. Following ref.~\cite{Li:2024bwq}, we call this the $(1\to k)$ \emph{splitting} and denote it by $\mathcal{A}_n^{(1\to k)}(1,2,\ldots,n)$. The label $1$ denotes the root and $k$ the distinguished leaf. Diagrammatically, the splitting follows the path that carries the root Lorentz index from $1$ to the distinguished leaf $k$. We refer to this path as the \emph{splitting route}, which is the path joining $1$ and $k$ illustrated by the red diameter in eq.~\eqref{splitting_diagram}.

A crucial feature of eq.~\eqref{eq:omega-expanded} is that the distinguished Lorentz index $\mu$ of the root pion is never transferred to a composite-gluon current. In both terms containing composite gluons, the distinguished Lorentz index $\mu$ remains on the outgoing pion current $\mc_\mu^{a_2}$, whereas the pure-$\mc$ source can transfer it among the three outgoing pion currents. Consequently, any $(1\to k)$ splitting route consists entirely of $\mc$ propagators connecting the root $1$ to the distinguished leaf $k$; composite-gluon subcurrents can dress this route but never form part of it. Here and in what follows, we refer to equations of the form~\eqref{eq:omega-expanded} with this property as \emph{root-index-preserving equations}.

At any local interaction encountered by the splitting route, the incoming and outgoing route currents therefore occupy two $\mc$ slots. We call the traversal \emph{sharp} if these two route slots are cyclically adjacent, and \emph{non-sharp} otherwise. For the pure-$\mc$ source in the ordering $[1234]$, this gives the three possibilities
\begin{align}
    \nonumber
    &(1\to2)_{\rm sharp}:\,\qquad-\mc_\mu^{a_2}\left(\mc^{a_3}\cdot\mc^{a_4}\right)\sim
    \raisebox{-2ex}{\scalebox{0.6}{\begin{tikzpicture}[
    scale=0.8,
    every node/.style={font=\small},
    vertex/.style={circle,fill=black,inner sep=1.4pt}]
    \node[vertex] (v1) at (0,0) {};
    \draw[red] (-1.15,0) node[left] {$1$} -- (v1);
    \draw (v1) -- (-0.75,-0.85) node[below left] {$4$};
    \draw[red] (v1) -- (1.05,0) node[right] {$2$};
    \draw (v1) -- (0.75,-0.85) node[below right] {$3$};
    \end{tikzpicture}}},
    \\
    \label{eq:sharp-nonsharp}
    &(1\to3)_{\rm non\text{-}sharp}:\quad2\mc_\mu^{a_3}\left(\mc^{a_2}\cdot\mc^{a_4}\right)\sim
    \raisebox{-4ex}{\scalebox{0.6}{\begin{tikzpicture}[
    scale=0.8,
    every node/.style={font=\small},
    vertex/.style={circle,fill=black,inner sep=1.4pt}]
    \node[vertex] (v2) at (0,0) {};
    \draw[red] (-1.05,0) node[left] {$1$} -- (v2);
    \draw (v2) -- (0.75,0.85) node[above right] {$2$};
    \draw[red] (v2) -- (1.05,0) node[right] {$3$};
    \draw (v2) -- (0.75,-0.85) node[below right] {$4$};
    \end{tikzpicture}}},
    \\
    \nonumber
    &(1\to4)_{\rm sharp}:\,\qquad-\mc_\mu^{a_4}\left(\mc^{a_2}\cdot\mc^{a_3}\right)\sim
    \raisebox{-2ex}{\scalebox{0.6}{\begin{tikzpicture}[
    scale=0.8,
    every node/.style={font=\small},
    vertex/.style={circle,fill=black,inner sep=1.4pt}]
    \node[vertex] (v3) at (0,0) {};
    \draw[red] (-1.05,0) node[left] {$1$} -- (v3);
    \draw (v3) -- (0.75,0.85) node[above right] {$3$};
    \draw[red] (v3) -- (1.05,0) node[right] {$4$};
    \draw (v3) -- (-0.75,0.85) node[above left] {$2$};
    \end{tikzpicture}}},
\end{align}
where the splitting route is highlighted in red. The same classification applies to the terms involving composite connection $A$ in eq.~\eqref{eq:omega-expanded}. Both $A_\nu\partial^\nu\mc_\mu$ placements are sharp. For the $A_\nu A^\nu\mc_\mu$ interaction, the placements $[1\alpha\beta2]$ and $[12\alpha\beta]$ are sharp, whereas $[1\alpha2\beta]$ is non-sharp. In the latter case, the two $A$ currents lie on opposite sides of the splitting route.

As a first advantage, splittings substantially reduce the combinatorial complexity involved in computing partial amplitudes. We illustrate this at four points. First, consider the $(1\to3)$ splitting of $\mathcal{A}_4(1,2,3,4)$. At four points, the only possible composite-gluon exchange is generated by the $A_\nu^\alpha\partial^\nu\mc_\mu$ term in eq.~\eqref{eq:omega-expanded}. If the splitting route were to end on leg $3$, the off-route $A$ current would have to contain the remaining leaves $\{2,4\}$. Since these legs do not form a consecutive block in the cyclic ordering $[1234]$, such a planar subcurrent is impossible. The $(1\to3)$ splitting therefore receives no composite-gluon exchange and is determined entirely by the pure-$\mc$ term,
\begin{equation}
    \mathcal{A}^{(1\to3)}_4(1,2,3,4)
    =\raisebox{-5ex}{\scalebox{0.8}{\begin{tikzpicture}[
    scale=0.8,
    every node/.style={font=\small},
    vertex/.style={circle,fill=black,inner sep=1.4pt}]
    \node[vertex] (v2) at (0,0) {};
    \draw[red] (-1.05,0) node[left] {$1$} -- (v2);
    \draw (v2) -- (0.75,0.85) node[above right] {$2$};
    \draw[red] (v2) -- (1.05,0) node[right] {$3$};
    \draw (v2) -- (0.75,-0.85) node[below right] {$4$};
    \end{tikzpicture}}}\propto s_{24}.
    \label{eq:four-point-HZ}
\end{equation}
For comparison, consider the adjacent splitting $(1\to2)$, for which a composite-gluon current can be formed from the consecutive leaves $\{3,4\}$. The pure-$\mc$ contribution and the composite-gluon exchange combine to give
\begin{equation}
    \mathcal{A}^{(1\to2)}_4(1,2,3,4)=\raisebox{-5ex}{\scalebox{0.8}{\begin{tikzpicture}[
    scale=0.8,
    every node/.style={font=\small},
    vertex/.style={circle,fill=black,inner sep=1.4pt}]
    \node[vertex] (v1) at (0,0) {};
    \draw[red] (-1.15,0) node[left] {$1$} -- (v1);
    \draw (v1) -- (-0.75,-0.85) node[below left] {$4$};
    \draw[red] (v1) -- (1.05,0) node[right] {$2$};
    \draw (v1) -- (0.75,-0.85) node[below right] {$3$};
    \end{tikzpicture}}}
    +\raisebox{-5ex}{%
    \scalebox{0.8}{%
        \begin{tikzpicture}[
            scale=0.8,
            every node/.style={font=\small},
            vertex/.style={
                circle,
                fill=black,
                inner sep=1.4pt
            },
            Aline/.style={
                decorate,
                decoration={
                    snake,
                    amplitude=1pt,
                    segment length=4pt
                },
                line width=0.8pt
            }
        ]
            \node[vertex] (v1) at (0,0) {};
            \node[vertex] (v1d) at (0,-0.5) {};

            \draw[red] (-1.15,0) node[left] {$1$} -- (v1);
            \draw[Aline] (v1) -- (v1d);
            \draw (v1d) -- (-0.75,-0.85) node[below left] {$4$};
            \draw[red] (v1) -- (1.05,0) node[right] {$2$};
            \draw (v1d) -- (0.75,-0.85) node[below right] {$3$};
        \end{tikzpicture}%
    }%
}
\propto -\frac12\left(s_{34}+s_{23}-s_{24}\right)
    =s_{24},
    \label{eq:four-point-adjacent-splitting}
\end{equation}
where four-point momentum conservation was used in the last equality. The two splittings thus reproduce the same partial amplitude, up to a common overall normalization.

\subsection{Hidden Zeros at arbitrary multiplicity}
\label{sec:two_derivative_hidden_zero}

The splittings provide a natural parametrization of the kinematic loci on which the HZs occur. For a non-adjacent splitting $(1\to k)$ with $3\leq k\leq n-1$, the HZ locus is defined by eq.~\eqref{eq:intro-HZ}. Remarkably, it has been shown that any $n$-point partial amplitude of the leading-order NLSM has HZs, i.e.~satisfies  \cite{Arkani-Hamed:2023swr}\footnote{We would like to emphasize that an $n$-point partial amplitude has all types of HZs, regardless of the splitting which one uses to calculate the amplitude; after all, different (non-physical) splittings all reproduce the same (physical) amplitude.}
\begin{equation}
\label{eq:HZ}
    \mathcal{A}^{(1\to k)}_n(1,2,\ldots,n)\circeq0,\qquad \forall k\in \left\{3,\dots,n-1\right\}
\end{equation}
where $\circeq$ denotes equality on the HZ locus~\eqref{eq:intro-HZ}\footnote{The splitting $(1\to k)$ distinguishes different classes of HZs. The \emph{Skinny} Zeros arise for $k=3$ and $k=n-1$, which contain the kinematic configurations underlying the Adler Zero. A generic value of $k$ gives the \emph{Rectangle} Zero.}.

The sharp/non-sharp distinction is particularly useful to discuss HZs at arbitrary multiplicity\footnote{In the following, our strategy will differ slightly from ref.~\cite{Li:2024bwq}, where one-pion-irreducible subdiagrams containing internal composite-gluon exchanges were collected into effective vertices $V_4,V_6,\ldots,V_n$. Here, we keep the elementary interactions in eqs.~\eqref{eq:omega-expanded} and \eqref{eq:A-expanded} explicit, and regard higher-multiplicity configurations as being generated recursively by attaching subcurrents to existing pion diagrams. This organization provides a natural and economical way to extend the leading-order HZ analysis to higher-derivative corrections within a common framework.}. For a fixed splitting $(1\to k)$, cutting an off-route propagator attached to the splitting route isolates a consecutive block of external legs. Since both the root $1$ and the distinguished leaf $k$ remain on the route, such a block lies entirely in either $U_k$ or $L_k$. Hence every off-route subcurrent is purely upper or purely lower.  

Denote a generic one-index upper and lower subcurrent by $J_U^\mu$ and $J_L^\mu$, respectively. Lorentz covariance and parity evenness imply that their free indices can only be carried by momenta belonging to the corresponding external blocks,
\begin{equation}
\label{eq:upper-lower-current}
    J_U^\mu=\sum_{i\in U_k}c_i p_i^\mu,
    \qquad J_L^\mu=\sum_{j\in L_k}d_j p_j^\mu .
\end{equation}
The coefficients $c_i$ and $d_j$ contain arbitrary internal propagators and scalar products. On the HZ locus,
\begin{equation}
    J_U\cdot J_L=\frac{1}{2}\sum_{i\in U_k}\sum_{j\in L_k} c_i d_j s_{ij} \circeq0 .
    \label{eq:upper-lower-orthogonality}
\end{equation}
For all vertices at the two-derivative level, a non-sharp traversal always contains precisely such an upper-lower contraction: for the pure-$\mc$ source, the two off-route $\mc$ currents lie on opposite sides and are directly Lorentz-contracted; for the $[1\alpha2\beta]$ placement of the $A_\nu A^\nu\mc_\mu$ interaction, the two $A$ currents lie on opposite sides and are contracted with each other. After arbitrary dressing, either contraction is of the form $J_U\cdot J_L$ and therefore vanishes by eq.~\eqref{eq:upper-lower-orthogonality}. Hence every diagram containing a non-sharp vertex vanishes individually on the HZ locus.

The only class of diagrams requiring some additional care consists of those for which every vertex on the splitting route is sharp. We will refer to these diagrams as {\it all-sharp diagrams}, which we will now discuss separately. 

\subsection{Block shuffle identity}
\label{sec:block_shuffle}

Fix the internal structure of all off-route subdiagrams and collect the structures attached at each position of the route into blocks. Let $\mathcal{U}_1,\ldots,\mathcal{U}_r$ and $\mathcal{L}_1,\ldots,\mathcal{L}_s$ denote the ordered upper and lower blocks, respectively. Note that throughout this discussion we restrict attention to non-adjacent splittings, for which $r,s\geq1$. Planarity fixes the relative order within each sequence, while the two sequences can be interlaced. We denote by $\Sh(r,s)$ the set of all such order-preserving longitudinal interleavings, the total number of which is given by $|\Sh(r,s)|=\binom{r+s}{r}=\tfrac{(r+s)!}{r!\,s!}$. 

The sum of interleavings is governed by the \emph{block shuffle identity}~\cite{Li:2024bwq}\footnote{Closely related reorganizations of tree diagrams have recently been employed to analyse HZ kinematics directly from Feynman diagrams~\cite{Zhou:2026fkg}. The root-leaf representation used here is closely related in spirit, but is specifically adapted to the covariant iterative equations~\eqref{eq:omega-expanded} and~\eqref{eq:A-expanded}. This form will be particularly useful for the higher-derivative extension below.}, which builds on two ingredients. Firstly, the contributions due to all shuffles have numerators that coincide on the relevant locus: if $N_\sigma$ denotes the product of route-vertex numerator factors for the shuffle $\sigma$, after extracting all common block-internal contributions, then
\begin{equation}
\label{eq:block-shuffle-numerator}
    N_\sigma\circeq N,\qquad \forall\sigma\in\Sh(r,s).
\end{equation}
Secondly, the sum of the route-propagator products over different shuffles vanishes on the HZ locus. We will discuss these properties separately.

For the numerator, a sharp pure-$\mc$ interaction is insensitive to the position of an opposite-side block. A sharp $A_\nu A^\nu\mc_\mu$ interaction is likewise independent of the cumulative route momentum: its two $A$ subcurrents lie on the same side and their contraction is entirely internal to the block. The only all-sharp route interaction whose numerator depends on the cumulative route momentum is therefore $A_\nu\partial^\nu\mc_\mu$. Consider an upper composite-gluon current $A_{\mathcal U}^\nu$ and let $Q^\nu$ be the cumulative momentum carried by the $\mc$ line on which the derivative acts. Exchanging this insertion with a neighbouring lower block of total momentum $p_{\mathcal L}$ shifts $Q^\nu\to Q^\nu\pm p_{\mathcal L}^\nu$. The corresponding numerator shift is proportional to
\begin{equation}
    A_{\mathcal{U}}\cdot p_{\mathcal{L}}\circeq0,
    \label{eq:block-numerator-shift}
\end{equation}
because $A_{\mathcal U}^\nu$ lies in the linear span of upper external momenta. The same argument holds with upper and lower swapped. Since the local vertex coefficients and the internal ordering of each block are unchanged, any two shuffles are related by a sequence of exchanges that leave the numerator invariant on the locus. 

We now turn to the denominator, which depends only on the order in which the upper and lower blocks are traversed. Let $u_m$ and $\ell_n$ denote the total momenta carried by the first $m$ upper and first $n$ lower blocks, respectively, with $u_0=\ell_0=0$, and define
\begin{equation}
x_m\equiv(p_1+u_m)^2,
\qquad
y_n\equiv(p_1+\ell_n)^2,
\qquad
x_0=y_0=0.
\label{eq:block-xy}
\end{equation}
After passing through $m$ upper and $n$ lower blocks, the splitting route carries momentum $Q_{mn}=p_1+u_m+\ell_n$. Since every upper momentum is orthogonal to every lower momentum on the HZ locus, $u_m\cdot\ell_n\circeq0$, and hence
\begin{equation}
\label{eq:block-propagator}
    Q_{mn}^2\circeq x_m+y_n .
\end{equation}

The physical route terminates on the external leaf $k$, so there is no propagator associated with the final point $(r,s)$. The sum over all block shuffles is therefore
\begin{equation}
S_{r,s}\equiv
\sum_{\sigma\in\Sh(r,s)}
\prod_{\substack{(m,n)\in\sigma\\(m,n)\neq(0,0),(r,s)}}
\frac{1}{x_m+y_n}.
\label{eq:block-shuffle-sum}
\end{equation}
Its boundary values are $S_{r,0}=\prod_{m=1}^{r-1}x_m^{-1}$ and $S_{0,s}=\prod_{n=1}^{s-1}y_n^{-1}$. For $r,s\geq1$, the final step of a shuffle comes either from $(r-1,s)$ or from $(r,s-1)$. In the full route, this penultimate point carries a propagator, giving
\begin{equation}
S_{r,s}
=\frac{S_{r-1,s}}{x_{r-1}+y_s}+\frac{S_{r,s-1}}{x_r+y_{s-1}}.
\label{eq:block-shuffle-recursion}
\end{equation}
Together with the boundary values, this recursion gives, by induction,
\begin{equation}
S_{r,s}
=\left(x_r+y_s\right)\prod_{m=1}^{r}\frac{1}{x_m}\prod_{n=1}^{s}\frac{1}{y_n}\circeq 0.
\label{eq:block-shuffle-identity}
\end{equation}
Indeed, since the blocks necessarily contain all elements of $U_k$ and $L_k$, momentum conservation gives $p_1+u_r+\ell_s=-p_k$. Eq.~\eqref{eq:block-propagator} then implies $x_r+y_s\circeq p_k^2=0$.

Combining this identity with the numerator invariance in eq.~\eqref{eq:block-shuffle-numerator} completes the all-sharp analysis. Indeed, if $\mathcal D_\sigma$ denotes the diagram associated with the shuffle $\sigma$ after extracting the common block-internal factors, then
\begin{equation}
\sum_{\sigma\in\Sh(r,s)}\mathcal D_\sigma
\circeq N S_{r,s}\circeq0.
\end{equation}
Together with the diagram-by-diagram vanishing of every configuration containing at least one non-sharp traversal, this proves the HZs of the two-derivative NLSM at arbitrary multiplicity. 

The simplest non-trivial example of the block shuffle identity is the $(1\to4)$ splitting at six points, with $U_4=\{2,3\}$ and $L_4=\{5,6\}$. Each side can enter either directly through a sharp pure-$\mc$ vertex or through the two-pion composite-$A$ current generated by eq.~\eqref{eq:A-expanded}. Up to a common overall normalization, the four corresponding shuffle families are
\begin{align}
&
\begin{tikzpicture}[baseline=-0.1cm,scale=0.5,
    line/.style={line width=0.8pt},
    route/.style={line width=1.05pt},
    vertex/.style={circle,fill=black,inner sep=1.35pt},
    every node/.style={font=\scriptsize}]
    \coordinate (a1) at (0,0);
    \coordinate (vU) at (1.3,0);
    \coordinate (vL) at (3.0,0);
    \coordinate (a4) at (4.3,0);
    \draw[route,red] (a1) -- (vU);
    \draw[route,red] (vU) -- node[above] {$x_1$} (vL);
    \draw[route,red] (vL) -- (a4);
    \node[left] at (a1) {$1$};
    \node[right] at (a4) {$4$};
    \node[vertex] at (vU) {};
    \node[vertex] at (vL) {};
    \draw[line] (vU) -- (0.75,0.95);
    \draw[line] (vU) -- (1.85,0.95);
    \node[above] at (0.75,0.95) {$2$};
    \node[above] at (1.85,0.95) {$3$};
    \draw[line] (vL) -- (2.45,-0.95);
    \draw[line] (vL) -- (3.55,-0.95);
    \node[below] at (2.45,-0.95) {$5$};
    \node[below] at (3.55,-0.95) {$6$};
\end{tikzpicture}
\;+\;
\begin{tikzpicture}[baseline=-0.1cm,scale=0.5,
    line/.style={line width=0.8pt},
    route/.style={line width=1.05pt},
    vertex/.style={circle,fill=black,inner sep=1.35pt},
    every node/.style={font=\scriptsize}]
    \coordinate (a1) at (0,0);
    \coordinate (vL) at (1.3,0);
    \coordinate (vU) at (3.0,0);
    \coordinate (a4) at (4.3,0);
    \draw[route,red] (a1) -- (vL);
    \draw[route,red] (vL) -- node[above] {$y_1$} (vU);
    \draw[route,red] (vU) -- (a4);
    \node[left] at (a1) {$1$};
    \node[right] at (a4) {$4$};
    \node[vertex] at (vL) {};
    \node[vertex] at (vU) {};
    \draw[line] (vL) -- (0.75,-0.95);
    \draw[line] (vL) -- (1.85,-0.95);
    \node[below] at (0.75,-0.95) {$5$};
    \node[below] at (1.85,-0.95) {$6$};
    \draw[line] (vU) -- (2.45,0.95);
    \draw[line] (vU) -- (3.55,0.95);
    \node[above] at (2.45,0.95) {$2$};
    \node[above] at (3.55,0.95) {$3$};
\end{tikzpicture}
\circeq
\frac{x_1+y_1}{x_1y_1}s_{23}s_{56}
\circeq0,
\notag\\[1.5em]
&
\begin{tikzpicture}[baseline=-0.1cm,scale=0.50,
vertex/.style={circle,fill=black,inner sep=1.4pt},
Aline/.style={decorate,
    decoration={snake, amplitude=1pt, segment length=4pt},line width=0.8pt}]
\coordinate (a) at (0,0); \coordinate (u) at (1.3,0);
\coordinate (l) at (3.0,0); \coordinate (b) at (4.3,0);
\coordinate (Au) at (1.3,1.05);
\draw[red] (a) -- (u) -- node[above,font=\scriptsize] {$x_1$} (l) -- (b);
\node[left,font=\scriptsize] at (a) {$1$};
\node[right,font=\scriptsize] at (b) {$4$};
\node[vertex] at (u) {}; \node[vertex] at (l) {};
\draw[Aline] (u)--(Au); \node[vertex] at (Au) {};
\draw (Au)--(0.75,1.85) node[above,font=\scriptsize] {$2$};
\draw (Au)--(1.85,1.85) node[above,font=\scriptsize] {$3$};
\draw (l)--(2.4,-1.0) node[below,font=\scriptsize] {$5$};
\draw (l)--(3.6,-1.0) node[below,font=\scriptsize] {$6$};
\end{tikzpicture}
\;+\;
\begin{tikzpicture}[baseline=-0.1cm,scale=0.50,
vertex/.style={circle,fill=black,inner sep=1.4pt},
Aline/.style={decorate,
    decoration={snake, amplitude=1pt, segment length=4pt},line width=0.8pt}]
\coordinate (a) at (0,0); \coordinate (l) at (1.3,0);
\coordinate (u) at (3.0,0); \coordinate (b) at (4.3,0);
\coordinate (Au) at (3.0,1.05);
\draw[red] (a) -- (l) -- node[above,font=\scriptsize] {$y_1$} (u) -- (b);
\node[left,font=\scriptsize] at (a) {$1$};
\node[right,font=\scriptsize] at (b) {$4$};
\node[vertex] at (l) {}; \node[vertex] at (u) {};
\draw (l)--(0.7,-1.0) node[below,font=\scriptsize] {$5$};
\draw (l)--(1.9,-1.0) node[below,font=\scriptsize] {$6$};
\draw[Aline] (u)--(Au); \node[vertex] at (Au) {};
\draw (Au)--(2.45,1.85) node[above,font=\scriptsize] {$2$};
\draw (Au)--(3.55,1.85) node[above,font=\scriptsize] {$3$};
\end{tikzpicture}
\circeq
\frac{x_1+y_1}{x_1y_1}(s_{12}-s_{13})s_{56}
\circeq0,
\notag\\[1.5em]
&
\begin{tikzpicture}[baseline=-0.1cm,scale=0.50,
vertex/.style={circle,fill=black,inner sep=1.4pt},
Aline/.style={decorate,
    decoration={snake, amplitude=1pt, segment length=4pt},line width=0.8pt}]
\coordinate (a) at (0,0); \coordinate (u) at (1.3,0);
\coordinate (l) at (3.0,0); \coordinate (b) at (4.3,0);
\coordinate (Al) at (3.0,-1.05);
\draw[red] (a) -- (u) -- node[above,font=\scriptsize] {$x_1$} (l) -- (b);
\node[left,font=\scriptsize] at (a) {$1$};
\node[right,font=\scriptsize] at (b) {$4$};
\node[vertex] at (u) {}; \node[vertex] at (l) {};
\draw (u)--(0.7,1.0) node[above,font=\scriptsize] {$2$};
\draw (u)--(1.9,1.0) node[above,font=\scriptsize] {$3$};
\draw[Aline] (l)--(Al); \node[vertex] at (Al) {};
\draw (Al)--(2.45,-1.85) node[below,font=\scriptsize] {$5$};
\draw (Al)--(3.55,-1.85) node[below,font=\scriptsize] {$6$};
\end{tikzpicture}
\;+\;
\begin{tikzpicture}[baseline=-0.1cm,scale=0.50,
vertex/.style={circle,fill=black,inner sep=1.4pt},
Aline/.style={decorate,
    decoration={snake, amplitude=1pt, segment length=4pt},line width=0.8pt}]
\coordinate (a) at (0,0); \coordinate (l) at (1.3,0);
\coordinate (u) at (3.0,0); \coordinate (b) at (4.3,0);
\coordinate (Al) at (1.3,-1.05);
\draw[red] (a) -- (l) -- node[above,font=\scriptsize] {$y_1$} (u) -- (b);
\node[left,font=\scriptsize] at (a) {$1$};
\node[right,font=\scriptsize] at (b) {$4$};
\node[vertex] at (l) {}; \node[vertex] at (u) {};
\draw[Aline] (l)--(Al); \node[vertex] at (Al) {};
\draw (Al)--(0.75,-1.85) node[below,font=\scriptsize] {$5$};
\draw (Al)--(1.85,-1.85) node[below,font=\scriptsize] {$6$};
\draw (u)--(2.4,1.0) node[above,font=\scriptsize] {$2$};
\draw (u)--(3.6,1.0) node[above,font=\scriptsize] {$3$};
\end{tikzpicture}
\circeq
\frac{x_1+y_1}{x_1y_1}s_{23}(s_{16}-s_{15})
\circeq0,
\notag\\[1.5em]
&
\begin{tikzpicture}[baseline=-0.1cm,scale=0.50,
vertex/.style={circle,fill=black,inner sep=1.4pt},
Aline/.style={decorate,
    decoration={snake, amplitude=1pt, segment length=4pt},line width=0.8pt}]
\coordinate (a) at (0,0); \coordinate (u) at (1.3,0);
\coordinate (l) at (3.0,0); \coordinate (b) at (4.3,0);
\coordinate (Au) at (1.3,1.05);
\coordinate (Al) at (3.0,-1.05);
\draw[red] (a) -- (u) -- node[above,font=\scriptsize] {$x_1$} (l) -- (b);
\node[left,font=\scriptsize] at (a) {$1$};
\node[right,font=\scriptsize] at (b) {$4$};
\node[vertex] at (u) {}; \node[vertex] at (l) {};
\draw[Aline] (u)--(Au); \node[vertex] at (Au) {};
\draw (Au)--(0.75,1.85) node[above,font=\scriptsize] {$2$};
\draw (Au)--(1.85,1.85) node[above,font=\scriptsize] {$3$};
\draw[Aline] (l)--(Al); \node[vertex] at (Al) {};
\draw (Al)--(2.45,-1.85) node[below,font=\scriptsize] {$5$};
\draw (Al)--(3.55,-1.85) node[below,font=\scriptsize] {$6$};
\end{tikzpicture}
\;+\;
\begin{tikzpicture}[baseline=-0.1cm,scale=0.50,
vertex/.style={circle,fill=black,inner sep=1.4pt},
Aline/.style={decorate,
    decoration={snake, amplitude=1pt, segment length=4pt},line width=0.8pt}]
\coordinate (a) at (0,0); \coordinate (l) at (1.3,0);
\coordinate (u) at (3.0,0); \coordinate (b) at (4.3,0);
\coordinate (Al) at (1.3,-1.05);
\coordinate (Au) at (3.0,1.05);
\draw[red] (a) -- (l) -- node[above,font=\scriptsize] {$y_1$} (u) -- (b);
\node[left,font=\scriptsize] at (a) {$1$};
\node[right,font=\scriptsize] at (b) {$4$};
\node[vertex] at (l) {}; \node[vertex] at (u) {};
\draw[Aline] (l)--(Al); \node[vertex] at (Al) {};
\draw (Al)--(0.75,-1.85) node[below,font=\scriptsize] {$5$};
\draw (Al)--(1.85,-1.85) node[below,font=\scriptsize] {$6$};
\draw[Aline] (u)--(Au); \node[vertex] at (Au) {};
\draw (Au)--(2.45,1.85) node[above,font=\scriptsize] {$2$};
\draw (Au)--(3.55,1.85) node[above,font=\scriptsize] {$3$};
\end{tikzpicture}
\circeq
\frac{x_1+y_1}{x_1y_1}(s_{12}-s_{13})(s_{16}-s_{15})
\circeq0.
\label{eq:six-point-block-shuffle}
\end{align}
This indeed nicely illustrates the cancellation among diagrams within each shuffle family.

\section{Higher-derivative generalizations $\mc^n$ at all orders} \label{sec:omega^n}

\subsection{Operators and chord diagrams}

Higher-derivative generalizations can be constructed systematically from the covariant building block $\mc_\mu$ and the covariant derivative $D_\mu$, combined into local $\mathrm{U}(N)_\text{L}\times\mathrm{U}(N)_\text{R}$-invariant operators. In this section, we first isolate the $\mc^n$ sector\footnote{Throughout this paper, $n$ denotes either the number of MC currents $\omega$ in an operator or the multiplicity of a flavor-ordered amplitude, depending on the context. The two coincide for the lowest-multiplicity contact amplitude generated by an operator containing $n$ MC currents, whereas nonlinear expansion and tree-level dressing can produce amplitudes with more than $n$ external legs.}. This is the simplest non-trivial class, whose Lorentz contractions are encoded by chord diagrams. Operators of the more general form $D^m\mc^n$ will be discussed in the next section.

For an even integer $n\geq4$, a parity-even $\mc^n$ deformation can be written as
\begin{equation}
\label{eq:omen-term}
\Delta\mathcal L_\Gamma=C_\Gamma\mathcal O_\Gamma,\qquad \mathcal{O}_{\Gamma}=\braket{12\cdots n}\eta_{\Gamma}^{\mu_1\cdots\mu_n}\mc_{\mu_1}^{a_1}\cdots\mc_{\mu_n}^{a_n},
\end{equation}
where all repeated flavor and Lorentz indices are summed. The displayed expression specifies an oriented single-trace representative. We restrict ourselves to reversal-even Hermitian interactions, obtained by combining the two orientations with equal coefficients. In the following, we work with a single orientation, with the reversed contribution understood whenever it is inequivalent under cyclicity. Overall normalization factors are absorbed into $C_\Gamma$\footnote{We restrict $C_\Gamma\in\mathbb R$. One may also construct Hermitian interactions that are odd under reversal by combining the two orientations with an imaginary relative coefficient; see ref.~\cite{Kampf:2021jvf} for the corresponding charge-conjugation classification.}. Consequently, contraction patterns related by cyclic rotations or reversals represent the same Hermitian operator class. $\Gamma$ specifies the Lorentz contraction pattern. Since all Lorentz indices are contracted pairwise with the metric, $\Gamma$ defines a perfect matching of the ordered set $\{1,\ldots,n\}$,
\begin{equation}
\label{eq:eta-gamma}
\eta_{\Gamma}^{\mu_1\cdots\mu_n}\equiv\prod_{(i,j)\in\Gamma}\eta^{\mu_i\mu_j}.
\end{equation}
We henceforth refer to $\eta_\Gamma$ as the matching tensor. 

This matching tensor, and hence the contraction pattern of an $\mc^n$ operator, admits a natural representation as a chord diagram. The ordered slots $\{1,\ldots,n\}$ are placed on a circle according to their single-trace ordering, and every pair $(i,j)\in\Gamma$ is represented by a chord connecting the corresponding slots. Trace cyclicity identifies diagrams related by rotations, while Hermitian conjugation identifies an ordering with its reversal. The relevant operator classes are therefore classified by perfect matchings modulo the dihedral action.

Starting at $n=4$, the only two inequivalent possibilities are 
\begin{equation}
\begin{array}{c}
\label{eq:ome4-graph}
	\braket{1234} \mc^{a_1}_\mu \mc^{a_2 \mu} \mc^{a_3}_\nu \mc^{a_4 \nu}= \chorddiagram{4}{0.6}{1/2, 3/4}{}\,, \qquad 
    \braket{1234} \mc^{a_1}_\mu \mc^{a_2}_\nu \mc^{a_3 \mu} \mc^{a_4 \nu}=  \chorddiagram{4}{0.6}{1/3, 2/4}{}\,.
\end{array}
\end{equation} 
For $n=6$ there are five dihedrally inequivalent perfect matchings. The first higher values for even $n$ are collected in table~\ref{tab:pure-omega-counts}; the complete enumeration is given by the sequence A054499~\cite{khruzin2000enumerationchorddiagrams}.

Turning to the resulting deformation of the EoMs, it will also be useful to introduce the cyclically permuted versions of the matching tensor. When slot $r$ is varied to obtain the EoM, trace cyclicity allows us to move it to the root position. The resulting relabelled matching and matching tensor are denoted by $\Gamma_{(r)}$ and $\eta_{\Gamma_{(r)}}$, respectively. The contribution of a single orientation to the deformed EoM then reads
\begin{align}
(\mathcal{E}_{\mc})_\mu^{a_1}
={}&-C_\Gamma\braket{12\cdots n}
\sum_{r=1}^{n}\eta_{\Gamma_{(r)}}^{\rho\nu_2\cdots\nu_n}
\sum_{i=2}^{n}\Bigg[
\left(\prod_{\substack{\ell=2\\ \ell\neq i}}^{n}\mc_{\nu_\ell}^{a_\ell}\right)
D_\rho D_{\nu_i}\mc_\mu^{a_i}
\notag\\
&\hspace{34mm}
+\sum_{\substack{j=2\\ j\neq i}}^{n}
\left(D_\rho\mc_{\nu_j}^{a_j}\right)
\left(D_{\nu_i}\mc_\mu^{a_i}\right)
\prod_{\substack{\ell=2\\ \ell\neq i,j}}^{n}
\mc_{\nu_\ell}^{a_\ell}
\Bigg]
\notag\\
&+C_\Gamma\braket{12\cdots(n+2)}
\Bigg[
-\left(
\mc_\mu^{a_2}\mc_\rho^{a_3}
-\mc_\mu^{a_3}\mc_\rho^{a_2}
\right)
\sum_{r=1}^{n}
\eta_{\Gamma_{(r)}}^{\rho\nu_4\cdots\nu_{n+2}}
\prod_{\ell=4}^{n+2}\mc_{\nu_\ell}^{a_\ell}
\notag\\
&\hspace{34mm}
+\left(
\mc_\mu^{a_{n+1}}\mc_\rho^{a_{n+2}}
-\mc_\mu^{a_{n+2}}\mc_\rho^{a_{n+1}}
\right)
\sum_{r=1}^{n}
\eta_{\Gamma_{(r)}}^{\rho\nu_2\cdots\nu_n}
\prod_{\ell=2}^{n}\mc_{\nu_\ell}^{a_\ell}
\Bigg].
\label{eq:omega-HD-iterative-expanded}
\end{align}
The detailed derivation is discussed in appendix~\ref{app:A}. The composite-connection equation is also deformed, but its explicit expansion is not needed below since composite connections enter only through off-route subcurrents.

\subsection{Hidden Zeros and connected chords}

It turns out that there is a very natural subclass of these higher-derivative operators that preserves the HZ property of the lowest-order Lagrangian. To see the subclass, we first discuss one particular contribution from which we derive the criterion. In the next subsection, we will show that this criterion guarantees all contributions to have HZs.

Consider the pure-$\mc$ part of the first two lines of eq.~\eqref{eq:omega-HD-iterative-expanded}, which uniquely determine the lowest-multiplicity amplitude. For a fixed external splitting $(1\to k)$, consider a local $n$-point vertex on the splitting route. Let $t\in\{2,\ldots,n\}$ denote the $\omega^{a_t}_\mu$-slot through which the splitting route continues towards the distinguished external leaf $k$. For the undressed lowest-multiplicity vertex, each slot corresponds to an external leg, so $t=k$, and the sum over $i$ in eq.~\eqref{eq:omega-HD-iterative-expanded} runs over all possible choices of $k$. After dressing, slot $t$ may instead carry a subcurrent containing leg $k$, so the two labels need not coincide. For a fixed diagram and splitting, $t$ is uniquely determined, and the corresponding local contribution is obtained by selecting $i=t$ in eq.~\eqref{eq:omega-HD-iterative-expanded}. Replacing both covariant derivatives by ordinary derivatives, the local vertex takes the form
\begin{align}
\notag
-&C_\Gamma \braket{12\cdots n}\sum_{r=1}^{n}
\eta_{\Gamma_{(r)}}^{\rho\nu_2\cdots\nu_n}\Bigg[
\mc_{\nu_2}^{a_2}\cdots\mc_{\nu_{t-1}}^{a_{t-1}}
\left(\partial_\rho\partial_{\nu_t}\mc_\mu^{a_t}\right)
\mc_{\nu_{t+1}}^{a_{t+1}}\cdots\mc_{\nu_n}^{a_n}
\\
\notag
&+\sum_{j=2}^{t-1}
\mc_{\nu_2}^{a_2}\cdots
\left(\partial_\rho\mc_{\nu_j}^{a_j}\right)\cdots
\mc_{\nu_{t-1}}^{a_{t-1}}
\left(\partial_{\nu_t}\mc_\mu^{a_t}\right)
\mc_{\nu_{t+1}}^{a_{t+1}}\cdots\mc_{\nu_n}^{a_n}
\\
&+\sum_{j=t+1}^{n}
\mc_{\nu_2}^{a_2}\cdots\mc_{\nu_{t-1}}^{a_{t-1}}
\left(\partial_{\nu_t}\mc_\mu^{a_t}\right)
\mc_{\nu_{t+1}}^{a_{t+1}}\cdots
\left(\partial_\rho\mc_{\nu_j}^{a_j}\right)\cdots
\mc_{\nu_n}^{a_n}
\Bigg].
\label{eq:HD-zeroA-fixed-splitting}
\end{align}
which makes the splitting structure explicit: the slots $2,\ldots,t-1$ lie on the upper side of the route, while the slots $t+1,\ldots,n$ lie on the lower side. 

The three lines distinguish whether the outer derivative $\partial_\rho$ acts on the route current or on an upper or a lower off-route current; however, the argument for the HZs is independent of it. Instead, we focus on the $\nu$-contractions of the broken MC components. For all non-sharp traversals, the splitting joining the root slot 1 to the leaf slot $t$ is non-adjacent. We require that this crosses one of the chords of the $\nu$-contractions between the upper and lower sides, for  all $\Gamma_{(r)}$ that differ from the original pairing by a cyclic relabeling. Chord diagrams for which this is true (for any non-adjacent pairing) are referred to as {\it connected} if the graph obtained by removing the solid circle from the diagram remains connected~\cite{stoimenow_number_2000}. For ordinary chord diagrams, this definition is equivalent to requiring that every non-adjacent splitting properly crosses at least one of the existing chords. Here, a splitting and a chord are said to {\it properly cross} if their four endpoints are distinct and alternate in cyclic ordering. For the pure-$\mc$ vertex considered here, the crossed chord gives an upper-lower contraction of the form~\eqref{eq:upper-lower-orthogonality}, so the contribution vanishes on the HZ locus. The extension to arbitrarily dressed vertices is established in the next subsection.

For illustration, the two chord diagrams for
$\mc^4$ are
\begin{equation}
\begin{array}{cccccc}
     \chorddiagram{4}{0.72}{1/3,2/4}{} & & & \chorddiagram{4}{0.72}{1/2,3/4}{}{red,dash pattern=on 4pt off 2pt:1/3} && \\[1.0cm] 
\end{array} \label{w4}
\end{equation}
where the first diagram is connected, whereas the second is disconnected. In the latter, the dashed \textcolor{red}{red} diagonal displays a non-adjacent splitting that does not properly cross either chord. For $n=4$, one of the two classes is therefore connected. Similarly, for $\mc^6$, we have
\begin{equation}
\begin{array}{cccccc}
      \chorddiagram{6}{0.72}{1/3,2/5,4/6}{} & \chorddiagram{6}{0.72}{1/4,2/5,3/6}{} & & 
     \chorddiagram{6}{0.72}{1/2,3/4,5/6}{}{red,dash pattern=on 4pt off 2pt:1/3} & \chorddiagram{6}{0.72}{1/2,3/5,4/6}{}{red,dash pattern=on 4pt off 2pt:1/3} & \chorddiagram{6}{0.72}{1/2,3/6,4/5}{}{red,dash pattern=on 4pt off 2pt:1/3}
\end{array} \label{w4andw6}
\end{equation}
and thus find that two of the five classes are connected. For higher $n$, the enumeration of connected perfect matchings modulo the dihedral action is shown in Table~\ref{tab:pure-omega-counts}, in which the numbers relevant for the first few orders are listed\footnote{Related enumerations of chord diagrams with only rotational symmetry were studied in ref.~\cite{stoimenow_number_2000}, where an exact recursive formula was obtained for arbitrary even $n$. The corresponding sequence is A007769 for the cyclic class and A018225 for its connected subclass. However, the enumeration required here is slightly more involved as one must account for both rotational and reflection symmetries. For an even number of vertices, the reflections fall into two classes, with axes passing through either opposite vertices or opposite edges. This prevents the simple one-parameter recursion from closing, since reflection-invariant diagrams must be resolved into separate symmetry sectors, and in general require additional boundary data. 
}. Remarkably, the ratio of connected to all $\mc^n$ contraction classes, modulo the dihedral action $D_n$, approaches
\begin{equation}
\frac{N_{\rm conn}(n)}{N_{\rm all}(n)}
\longrightarrow \frac{1}{e},
\qquad n\to\infty.
\label{eq:connected-chord-asymptotics}
\end{equation}
This extends the asymptotic result for labeled chord diagrams in ref.~\cite{10.1007/978-3-662-04166-6_17} to chord diagrams modulo dihedral symmetry.

\begin{table}[t]
\centering
\begin{tabular}{|c|rrrrrrrrr|}
\hline
operator
&\, $\mc^4$ & $\mc^6$ & $\mc^8$ & $\mc^{10}$
& $\mc^{12}$ & $\mc^{14}$ & $\mc^{16}$ & $\mc^{18}$ & $\cdots$ \\
\hline
A054499
& 2 &  5 & 17 & 79 & 554 & 5283 & 65346 & 966156& $\cdots$\\
connected subclasses
& 1 & 2 & 6 & 25 & 165 & 1542 & 19343 & 292482& $\cdots$\\
\hline
\end{tabular}
\caption{Dihedrally inequivalent $\mc^n$ contraction patterns (A054499~\cite{khruzin2000enumerationchorddiagrams}) and the connected subclass.}
\label{tab:pure-omega-counts}
\end{table}

Finally, we would like to comment on the necessity of the HZ criterion. This section demonstrates that connectedness of the chord diagrams is a sufficient condition to generate HZs at all multiplicities; however, it could be that other (linear combinations of) operators also have HZs, while not being connected. We have explicitly checked that this is not the case up to and including $\mc^{18}$: besides those corresponding to connected chords, there are no additional (linear combinations of) operators that have HZs\footnote{Throughout this work, following ref.~\cite{Arkani-Hamed:2023swr}, we assume a sufficiently large spacetime dimension so that no additional kinematic identities constrain the amplitudes. In lower dimensions, identities such as Gram determinant relations~\cite{Abreu:2024fei} can produce accidental zeros at low multiplicity, including for operators associated with non-connected chord diagrams. Such dimension-specific degeneracies are not part of the generic HZ criterion discussed here.}. We conjecture that this pattern continues to hold for higher multiplicities, as, generically, the kinematic space increases faster than the number restrictions resulting from HZs, and hence no additional HZ-compatible directions arise from disconnected chord diagrams or their linear combinations at higher orders.

\subsection{All-multiplicity Hidden Zeros}

We now discuss the proof that every connected $\mc^n$ interaction preserves the HZ associated with every splitting $(1\to k)$ at arbitrary tree multiplicity. The proof follows the same sharp/non-sharp organization as in the two-derivative theory, now applied to the explicit root-index-preserving equation~\eqref{eq:omega-HD-iterative-expanded}.  

Expanding the covariant derivatives in eq.~\eqref{eq:omega-HD-iterative-expanded} produces a finite set of local vertices. The first two lines generate the pure-$\mc$ (or zero-$A$) contribution when both covariant derivatives are replaced by ordinary derivatives (as discussed in the previous subsection), together with its one-$A$ and two-$A$ covariant completions. The one-$A$ sector includes both terms in which an ordinary derivative acts on $\omega$ or the composite connection, i.e. $A\,\partial\mc$ and $(\partial A)\,\mc$. The last two lines give the explicit $(n+2)$-contact contribution. Each of these local vertices can in principle be traversed sharply or non-sharply.

\paragraph{Non-sharp vertices with composite connections.} We first collect the non-sharp vertices. Following the discussion with ordinary derivatives in the previous subsection, we now consider the insertion of composite gluons. For the same fixed splitting $(1\to k)$, the one-$A$ and two-$A$ vertices follow from simply covariantising eq.~\eqref{eq:HD-zeroA-fixed-splitting}: one or both ordinary derivatives are replaced by the corresponding connection terms, with the trace structure adjusted accordingly. Schematically, this yields
\begin{equation}
\begin{aligned}
&\mathrm{i}C_\Gamma\left(\braket{\cdots\alpha t\cdots}
-\braket{\cdots t\alpha\cdots}
\right)\{A\partial\mc,(\partial A)\mc,\ldots\}
\\
&\quad+C_\Gamma
\left(\braket{\cdots\alpha\beta t\cdots}
-\braket{\cdots\alpha t\beta\cdots}
-\braket{\cdots\beta t\alpha\cdots}
+\braket{\cdots t\beta\alpha\cdots}
\right)AA\mc+\cdots,
\end{aligned}
\end{equation}
If, after removing the explicit $A$ slots, the resulting pure-$\mc$ traversal is already non-sharp, the argument above applies directly: connectedness of $\Gamma_{(r)}$ guarantees a Lorentz-contraction chord crossing the local splitting $(1,t)$, and the dressed numerator contains an upper-lower contraction. The only new possibility is therefore a vertex for which the underlying pure-$\mc$ traversal is sharp, while the insertion of one or two composite-$A$ currents makes the full vertex non-sharp. 

In the latter case, the root slot $1$ and the leaf slot $t$ are adjacent in the original cyclic word. Consider an $A_\lambda$ insertion lying between these two route slots. Its Lorentz index $\lambda$ is inherited from one of the covariant-derivative indices appearing in eq.~\eqref{eq:omega-HD-iterative-expanded}, and its contraction partner is fixed by the same matching tensor $\eta_{\Gamma_{(r)}}$. Since a connected chord diagram cannot contain an adjacent contraction chord, this index cannot be paired with the neighbouring route slot. Its partner must therefore belong to one of the remaining slots of the original cyclic word, all of which lie on the complementary side of the splitting once the $A_\lambda$ insertion separates the two route slots. Consequently, the numerator contains a contraction of the form $A_U\cdot J_L$ or $A_L\cdot J_U$, and hence vanishes on the HZ locus by eq.~\eqref{eq:upper-lower-orthogonality}. Terms in which the remaining ordinary derivative acts on a composite-$A$ current do not affect this conclusion: they modify only the momentum dependence of that one-sided current, while leaving its Lorentz pairing unchanged. 

For the connected $\mc^4$ diagram (on the left of \eqref{w4}), the insertion of a composite connection can be illustrated by
\begin{equation}
	\label{eq:gluonmu}
    \chorddiagram[nodes={1/red}]{4}{1}{1/3,2/4}{}{red,dash pattern=on 4pt off 2pt:1/2} \to \chorddiagram[nodes={1/red, 2/green}, gaps={2/20}]{5}{1}{1/4,3/5}{}{red,dash pattern=on 4pt off 2pt:1/3}{green:2/4} + \chorddiagram[nodes={1/red, 2/green}, gaps={2/20}]{5}{1}{1/4,3/5}{}{red,dash pattern=on 4pt off 2pt:1/3}{green:2/5}
\end{equation}
where the chord going to the gluon and its corresponding vertex have been drawn in green.

The same conclusion holds for the two-$A$ completion. The two indices of connections inherited from the adjacent route positions cannot be contracted with each other through $\eta_{\Gamma_{(r)}}$, since such a pairing would correspond to a contraction chord joining two adjacent slots in the underlying pure-$\mc$ diagram, which is incompatible with connectedness. The inserted $A$ currents must therefore be contracted with an off-route current in the complementary interval, again producing an upper-lower contraction and hence vanishing by eq.~\eqref{eq:upper-lower-orthogonality}. 

\paragraph{Non-sharp contact vertices.} It remains to consider the $(n+2)$-contact term, following from the last two lines in eq.~\eqref{eq:omega-HD-iterative-expanded}. For this contribution, it is more convenient to introduce the shorthand
\begin{align}
\label{eq:P-fixed}
\mathcal P_\Gamma^\rho(2,\ldots,n)&\equiv\sum_{r=1}^{n}\eta_{\Gamma_{(r)}}^{\rho\nu_2\cdots\nu_n}\prod_{\ell=2}^{n}\mc_{\nu_\ell}^{a_\ell},
\end{align}
The first $(n+2)$-current structure takes the form
\begin{equation}
-\left(\mc_\mu^{a_2}\mc_\rho^{a_3}-\mc_\mu^{a_3}\mc_\rho^{a_2}\right)
\mathcal P_\Gamma^\rho(4,\ldots,n+2).
\end{equation}
Recall that $\mu$ represents the distinguished index, therefore defining the splitting.
Only the second term leads to a non-sharp local traversal, with the distinguished index carried by slot $3$. In this case, slot $2$ lies in $U_3$, whereas all slots entering $\mathcal P_\Gamma^\rho(4,\ldots,n+2)$ lie in $L_3$, so that
\begin{equation}
\mc_\rho^{a_2}\mathcal P_\Gamma^\rho(4,\ldots,n+2)\circeq 0.
\end{equation}
The second $(n+2)$-contact structure gives the analogous configuration at the other end of the trace: $(1\to n+2)$ is sharp, whereas $(1\to n+1)$ is non-sharp and contains
\begin{equation}
\mc_\rho^{a_{n+2}}\mathcal P_\Gamma^\rho(2,\ldots,n)\circeq0.
\end{equation}
Therefore, every non-sharp contribution due to connected chord diagrams vanishes individually. Diagrammatically, for the connected $\mc^4$ diagram, this corresponds to 
	\begin{equation}
		\chorddiagram[nodes={1/red}]{4}{1}{1/3, 2/4}{} \rightarrow \chorddiagram[nodes={1/red}, gaps={3/20, 2/20}]{6}{1}{2/5, 4/6}{}{red,dash pattern=on 4pt off 2pt:1/3}
	\end{equation} 

\paragraph{All-sharp block-shuffle cancellation.} We now turn to the proof that all-sharp cancellation follows directly from the two-derivative result. Since the $\mc^n$ deformation does not modify the propagators along the splitting route, the propagator argument of the block shuffle identity~\eqref{eq:block-shuffle-identity} remains unchanged. It is therefore sufficient to show that every sharp higher-derivative vertex satisfies the same numerator-equivalence condition~\eqref{eq:block-shuffle-numerator}.

Consider first the zero-$A$ part of eq.~\eqref{eq:omega-HD-iterative-expanded}. Any dependence on the cumulative route momentum $Q$ arises from derivatives acting on the daughter current carrying the distinguished index $\mu$. For a sharp traversal, connectedness forbids a Lorentz-contraction chord between the two adjacent route slots, $1$ and $t$. Consequently, every Lorentz index carried by the route momentum is paired through $\eta_{\Gamma_{(r)}}$ with an off-route current in the same-side block.

Under an adjacent exchange of an upper and a lower block, the cumulative route momentum changes as $Q\to Q+\delta Q$, where $\delta Q$ is the momentum of the block moved across the vertex. Every occurrence of $Q$ carries a Lorentz index whose contraction partner belongs to the original same-side block. Expanding the shifted numerator, every term in $N(Q+\delta Q)-N(Q)$ necessarily contains at least one factor in which $\delta Q$ is contracted with a current on the opposite side. Such a factor is of the form $J_U\cdot J_L$ and therefore vanishes by eq.~\eqref{eq:upper-lower-orthogonality}. Note that this applies equally when the two derivatives act simultaneously on the daughter current and when only one of them does, so the complete zero-$A$ sharp vertex obeys the numerator-equivalence condition~\eqref{eq:block-shuffle-numerator}.

The same reasoning applies to the one-$A$ completion. If the traversal remains sharp, the inserted composite-$A$ current belongs to the same-side block. Terms with no derivative acting on the route current are independent of the cumulative route momentum, while the remaining terms depend on it only through a Lorentz index paired with a same-side off-route current. Their variation under a block exchange is therefore again proportional to an upper-lower contraction. Moreover, the sharp orientations of two-$A$ and $(n+2)$-contact terms carry no dependence on the cumulative route momentum and hence satisfy the same condition trivially.

Combining these results, connected chord diagrams give rise to high-derivative interactions that preserve all types of HZs at arbitrary tree multiplicity. Since the argument applies to diagrams with multiple insertions of such vertices, the result also holds to arbitrary order in their Wilson coefficients, without need for additional operators at higher multiplicities. The same conclusion holds for linear combinations of these interactions.

\section{Higher-derivative generalizations $D^m \omega^n$ at all orders}\label{sec:D^m omega^n}
\subsection{Generalized chord diagrams}
We now extend the analysis to operators containing explicit covariant derivatives, schematically denoted by $D^m\mc^n$. Before reduction by integration by parts or EoMs, a general single-trace operator can be written as\footnote{To derive the deformed EoM, we first need the variation of the covariant derivative of the MC current. Using \eqref{eq:mc-variations}, we obtain
\begin{equation}
\label{eq:deltaDOM}
\begin{aligned}
\delta (D_\mu \omega^a_\nu)
= \delta \bigl(\partial_\mu \omega^a_\nu
- f^a_{\alpha b}\omega^b_\nu A^\alpha_\mu\bigr) = D_\mu \delta\omega^a_\nu
- f^a_{\alpha b}\omega^b_\nu\delta A^\alpha_\mu = D_\mu\delta\mc_\nu^a
-\langle[a,b][c,d]\rangle\,\mc_\nu^b\epsilon^c\mc_\mu^d.
\end{aligned}
\end{equation}
}
\begin{equation}
\label{eq:general-Dm-omega-n}
\mathcal O_{\Gamma,\boldsymbol r}=\langle a_1\cdots a_n\rangle\,\eta_\Gamma^{\mu_1\cdots\mu_n\nu_1\cdots\nu_m}\prod_{i=1}^{n}\left(D_{\nu_{s_i+1}}\cdots D_{\nu_{s_i+r_i}}\mc_{\mu_i}^{a_i}\right), s_i=\sum_{j<i}r_j.
\end{equation}
Here, $\boldsymbol r=(r_1,\ldots,r_n)$ specifies the distribution of the $m$ covariant derivatives acting on the individual $\omega$ current, with an empty derivative product understood as the identity as well as
\begin{equation}
    r_i\geq0, \qquad \sum_{i=1}^{n}r_i=m.
\end{equation}
The matching tensor $\eta_\Gamma$ denotes a complete pairwise contraction of all $m+n$ Lorentz indices. The ordering of covariant derivatives within each factor is part of the operator specification. We choose representatives without contractions between Lorentz indices belonging to the same differentiated MC current. Such contractions can be eliminated in favor of terms with fewer explicit covariant derivatives using the MC identities and the leading-order EoMs.

As in the $\mc^n$ case, these operators admit a graphical representation in terms of what we call {\it generalized chord diagrams}. The $n$ vertices are placed on a circle in the cyclic order of the $\omega$ currents. Unlike in ordinary chord diagrams, each vertex may carry multiple Lorentz-index slots: one from the $\omega$ current itself and $r_i$ from its covariant derivatives. Accordingly, multiple contraction chords may meet at the same vertex. Since Lorentz indices are contracted pairwise, a $D^m\mc^n$ operator is represented by $(m+n)/2$ contraction chords. A simple example is
\begin{equation}
 \braket{abcd} \omega^a_\mu D_\nu \omega^b_\rho \omega^{c \mu} D^\nu \omega^{d \rho} = \chorddiagram{4}{1}{1/3, 2/4}{2/4}. 
 \label{eq:c242}
\end{equation}
Solely for visualization purposes, we distinguish contractions involving only $\omega$ currents from those involving at least one covariant derivative, drawing the latter in \textcolor{blue}{blue}\footnote{A generalized chord diagram records the Lorentz-contraction pattern and the slots carrying covariant derivatives, but does not in general fix their ordering. Different derivative orderings give the same lowest-multiplicity contact amplitude and can differ by operators with fewer covariant derivatives and more MC currents. We choose the ordering according to the clockwise positions of the contracted vertices, with the explicit ordering specified in the operator expressions.}. 

Generalized chord diagrams do not necessarily represent independent operators at a given order in the Wilson coefficient. \emph{EFT operator reduction} through integration by parts, the MC identities~\eqref{eq:mc-equation}, and the leading-order EoM~\eqref{eq:leading-eom} can relate distinct contraction patterns, potentially even those corresponding to operators with different numbers of explicit covariant derivatives\footnote{Operator independence can also be characterized through on-shell amplitude data, after accounting for EFT operator reduction. In general, amplitudes at several multiplicities may be required to distinguish all independent operator directions. There is a one-to-one correspondence between operators at a given $D^m \mc^n$ and the $n$-point amplitudes which they generate, known as soft building blocks in the terminology of \cite{Low:2019ynd} and \cite{Dai:2020cpk}. We use this perspective in section~\ref{sec:p8}.}. For example,
\begin{equation}
\label{eq:ibp242}
\chorddiagram{4}{1}{1/3,2/4}{2/4}
+2\,\chorddiagram{4}{1}{1/3,2/4}{3/4}
\simeq
2\,\chorddiagram{6}{1}{1/3,2/6,4/5}{}
-2\,\chorddiagram{6}{1}{1/3,2/5,4/6}{}.
\end{equation}
This relates different six-derivative representatives. Here, $\simeq$ denotes an equivalence modulo EFT operator reduction, valid to linear order in the Wilson coefficients\footnote{However, the full deformed-EoM redundancies generally induce additional interactions at higher orders in the Wilson coefficients. These contributions must be taken into account when studying HZ in the presence of multiple higher-derivative interactions.}.

The introduction of explicit covariant derivatives brings two additional ingredients into the HZ analysis: contractions involving derivative indices and curvature terms generated by commuting covariant derivatives. Both can modify the local Lorentz structures encountered by the splitting route. As in the $\mc^n$ sector, the all-multiplicity HZ argument requires controlling non-sharp traversals and establishing numerator invariance for all-sharp block shuffle configurations. We distinguish two classes of generalized chord diagrams according to whether they contain contractions between cyclically adjacent slots. We examine how the two requirements are realized in each class in the following subsections.

\subsection{Saturated chords without adjacent contractions}
We first restrict attention to generalized chord diagrams in which no chord connects cyclically adjacent current insertions. We call such a diagram {\it saturated} if, when adding an additional chord connecting any two non-adjacent vertices, it properly crosses at least one of the already existing chords, including those associated with covariant derivatives. For ordinary chord diagrams, this condition is equivalent to the connectedness condition introduced in section~\ref{sec:omega^n}. In the generalized case, however, saturation is a combinatorial property of the contraction pattern and does not, by itself, establish HZs at arbitrary multiplicity. Saturation and the absence of adjacent contractions motivate a criterion for all-multiplicity HZs, which we examine through the covariant EoMs.

Rather than showing the corresponding deformed EoM for an arbitrary $D^m\mc^n$ operator, we begin with the $D^2\mc^4$ operator~\eqref{eq:c242}, whose generalized chord diagram is saturated and does not contain adjacent contractions. The covariant variation of operator~\eqref{eq:c242} gives the following contribution to the covariant second-order equation:
\begin{equation}
\label{eq:eom242}
\begin{aligned}
(\mathcal E_\omega)^a_\mu={}&
2C\braket{abcd}D_\mu D_\nu
\Bigl(
-D_\rho\omega^b_\tau\,\omega^{c\nu}D^\rho\omega^{d\tau}
+D_\rho(\omega^b_\tau D^\rho\omega^{c\nu}\omega^{d\tau})
\Bigr)\\
&+2C\braket{abcdef}D_\mu\Bigl(
-2\omega^b_\nu\omega^c_\rho D_\tau\omega^{d\nu}\omega^{e\rho}\omega^{f\tau}\\
&\hspace{35mm}
+\omega^b_\rho D_\tau\omega^c_\nu\omega^{d\rho}\omega^{e\tau}\omega^{f\nu}
+\omega^b_\nu\omega^c_\rho\omega^d_\tau D^\rho\omega^{e\nu}\omega^{f\tau}
\Bigr),
\end{aligned}
\end{equation}
with $C$ the corresponding Wilson coefficient.

The contributions in eq.~\eqref{eq:eom242} can be separated according to the number of flavor indices in their traces: the terms proportional to $\braket{abcd}$ belong to the first category, while those proportional to $\braket{abcdef}$ belong to the second.

We first consider the former, which can be analysed similarly to the $\mc^n$ case. Although~\eqref{eq:eom242} has not been explicitly brought into root-index-preserving form, the relevant Lorentz contractions can be traced through this procedure without displaying the full expansion. The main difference is that commuting covariant derivatives generates additional contributions involving the composite connection $A$ and the $\mc$ current, whose Lorentz indices need not coincide with those of the outer derivatives $D_\mu$ and $D_\nu$. For the non-adjacent contraction structure considered here, the resulting terms must therefore be examined to determine whether non-sharp traversals retain an upper-lower contraction. As these indices also do not correspond to adjacent contractions, the argument for all-multiplicity HZs is the same as for $\mc^n$.

We next consider the terms proportional to $\braket{abcdef}$, which arise from the variation of the composite connection $A$ and can be taken to have a fixed root in their corresponding chord diagram. The original diagram can be viewed as having its root vertex split into three vertices, one of which remains the root, while the other two are connected by chords to the original position of the root vertex. This structure arises from the introduction of the two flavor indices in eq.~\eqref{eq:deltaDOM}. For the example at hand, 
\begin{equation}
  \chorddiagram[nodes={1/red}]{4}{1}{1/3, 2/4}{1/3} \rightarrow \chorddiagram[nodes={1/red, 2/green, 6/green}, gaps={2/20, 6/70}]{6}{1}{2/4, 3/5}{4/6} - \chorddiagram[nodes = {1/red, 5/green, 6/green}, gaps={5/50,6/20}]{6}{1}{2/4, 3/6}{3/5} - \chorddiagram[nodes = {1/red, 2/green, 3/green}, gaps={2/20,3/20}]{6}{1}{2/5, 4/6}{3/5} + \chorddiagram[nodes={1/red, 2/green, 6/green}, gaps={2/20, 6/70}]{6}{1}{4/6, 3/5}{2/4}.
  \label{eq:deltaACD}
\end{equation}
For clarity, the fixed root is highlighted in red, while the vertices resulting from its splitting are highlighted in green. Depending on the chosen splitting, the root may be connected to any of the other vertices. Therefore, the corresponding splitting chord is omitted to preserve generality. Since the original diagram contains no adjacent contractions, every splitting originating from the root must properly cross at least one chord. Indeed, the only additional splittings that need to be considered are those that were originally sharp but become non-sharp after the splitting of the root vertex\footnote{In \eqref{eq:deltaACD} the $(1\to2)$ splitting becomes non-sharp in the first, third and fourth new contributions, where it always properly crosses one of the new chords.}.

When multiple covariant derivatives act on the same $\mc$, the situation changes slightly. For a $\delta A$ generated by a given covariant derivative, all outer derivatives can be integrated by parts, giving rise to chords connected to the red vertex, while the inner derivatives generate chords connected to the newly introduced vertex that is not involved in the blue contraction. Such local vertex splittings preserve saturation: every new non-adjacent auxiliary chord either inherits a crossing from the original diagram or crosses a chord attached to an intermediate new vertex.

\subsection{Saturated chords with adjacent contractions}
\label{sec:adjacent}
Operators represented by saturated generalized chord diagrams with adjacent contractions do not necessarily preserve HZs at arbitrary multiplicity. In the examples considered here and in appendix~\ref{sec:contact-amplitudes}, the first violation occurs at multiplicity $n+2$. We will show below, using a $D^2\mc^4$ example, how the HZ-violating contributions can be canceled by adding suitable higher-point operators. We will then proceed to show that such a completion is always possible, thus, that any operator which can be represented by a saturated chord diagram with the required completions, will have all types of HZs.

At higher orders in the Wilson coefficient, further corrections may be required, leading to an infinite tower of interactions. This reflects the fact that repeated insertions of the deformation contribute at increasingly high derivative orders. For calculations truncated at a fixed derivative order, only finitely many terms in this tower contribute.

As an example, consider the $D^2\mc^4$ operator with an adjacent contraction,
\begin{equation}
  C\braket{abcd} D_\nu \omega^a_\mu D^\nu \omega^{b}_\rho \omega^{c \mu} \omega^{d \rho} = \chorddiagram{4}{1}{1/3, 2/4}{1/2}.
  \label{eq:d2o4nonhz}
\end{equation}
Its contribution to the second-order EoM is
\begin{equation}
  \begin{aligned}
    (\mathcal{E}_\omega)^a_\mu = -C \braket{abcd}& D_\mu D_\nu \left(\omega^b_\tau  D_\rho \omega^{c \nu} D^\rho \omega^{d \tau} + D_\rho \omega^b_\tau D^\rho \omega^{c \nu} \omega^{d \tau} \right.\\ & -    \left.\overbracket[0.5pt][3pt]{\underbracket[0.5pt][3pt]{D_\rho (D^\rho} \omega^b_\tau \omega^{c \nu} \omega^{d \tau}  + \omega^b_\tau \omega^{c \nu} D^\rho} \omega^{d \tau} ) \right) + (\delta A)^a_\mu
  \end{aligned}
  \label{eq:D2omega4_adjacent}
\end{equation}
where the $\delta A$ term was not written explicitly as it will be discussed separately.

In the diagrammatic approach, contractions between the root momentum and its neighboring momenta (represented by the connecting lines in the equation) are problematic for two reasons. First, commuting derivatives generates terms whose chords do not properly cross the corresponding splittings. Second, contracting the root momentum with either the first or the last momentum passing through the vertex violates the numerator-equivalence condition~\eqref{eq:block-shuffle-numerator} required for the block shuffle identity. To resolve these issues, we introduce the {\it block-shuffle-preserving} form of the second-order EoMs, in which the problematic contractions are eliminated by expanding the second bracket and using the leading-order EoMs to replace $D^2 \omega^b_\tau$ and $D^2 \omega^{d \tau}$, respectively. This leads to:
\begin{align}
    (\mathcal{E}_\omega)^a_\mu = -C  \braket{abcd} D_\mu D_\nu & (\omega^b_\tau  D_\rho \omega^{c \nu} D^\rho \omega^{d \tau} + D_\rho \omega^b_\tau D^\rho \omega^{c \nu} \omega^{d \tau} \notag\\ & -  D_\rho \omega^b_\tau D^\rho(\omega^{c \nu} \omega^{d \tau})  - D_\rho(\omega^b_\tau \omega^{c \nu}) D^\rho \omega^{d \tau}  ) + (\delta A)^a_\mu \notag\\ &
    \hspace{-2.5cm}- C\braket{abcdef} D_\mu D_\nu (\omega^b_\sigma \omega^{c \sigma} \omega^d_\tau \omega^{e \nu} \omega^{f \tau} - 2 \omega^b_\sigma \omega^c_\tau \omega^{d \sigma} \omega^{e \nu} \omega^{f \tau} + \omega^b_\tau \omega^c_\sigma \omega^{d \sigma} \omega^{e \nu} \omega^{f \tau}  \notag\\ & + \omega^b_\tau \omega^{c \nu} \omega^d_\sigma \omega^{e \sigma} \omega^{f \tau} - 2 \omega^b_\tau \omega^{c \nu} \omega^d_\sigma \omega^{e \tau} \omega^{f \sigma}  + \omega^b_\tau \omega^{c \nu} \omega^{d \tau} \omega^e_\sigma \omega^{f \sigma})   \notag\\ & \hspace{-2.5cm} + C\braket{abcd} D_\mu D_\nu ((\mathcal{E}_\omega)_\tau^b \omega^{c \nu} \omega^{d \tau} + \omega^b_\tau \omega^{c \nu} (\mathcal{E}_\omega)^{d \tau}).
\end{align}
By the Leibniz rule, the four-current bracket reduces to the required non-adjacent contraction structure: the non-sharp traversals contain an upper-lower contraction, while sharp traversals satisfy the numerator-equivalence condition~\eqref{eq:block-shuffle-numerator}. It therefore satisfies all types of HZs at all orders. The six-current contributions are represented by the following chord diagrams, with the allowed root positions indicated in red:
\begin{equation}
  \chorddiagram[nodes={1/red, 4/red, 5/red, 6/red}]{6}{1}{1/5, 2/3, 4/6}{} \hspace{1cm} \chorddiagram[nodes={2/red, 3/red, 5/red, 6/red}]{6}{1}{1/4, 2/6, 3/5}{}
  \label{eq:bl-preserving}
\end{equation}
and the terms proportional to $(\mathcal E_\omega)_\tau$ contribute at higher orders in the Wilson coefficients. For the present six-derivative deformation, their first contribution is at $\mathcal O(C^2p^{10})$ without other Lagrangian contributions\footnote{Mixed insertions with additional four-derivative interactions can instead contribute at $\mathcal O(CC_4p^8)$.}. Such contributions can be treated using the same procedure for generating block-shuffle-preserving equations.

We now turn to the $\delta A$ contribution in eq.~\eqref{eq:D2omega4_adjacent}. As in the nonadjacent case, this corresponds to splitting the derivative vertex into three parts, with the distinction that some of the resulting contributions are now adjacent.
\begin{equation}
  (\delta A)^a_\mu =- C\braket{abcdef}D_\mu ( \omega^b_\nu D^\nu \omega^c_\sigma \omega^d_\rho \omega^{e \sigma} \omega^{f \rho} + \omega^b_\sigma \omega^c_\rho \omega^{d \sigma} D_\nu \omega^{e \rho} \omega^{f \nu}  + \text{nonadjacent}) 
\end{equation}
Using the Leibniz rule and the leading-order EoM, the adjacent contribution can be written, up to non-adjacent terms and higher-order corrections, as
\begin{equation}
\left.(\delta A)^a_\mu\right|_{\mathrm{adj},\,\mathcal O(C)}=-C\braket{abcdef}D_\mu D_\nu\left(\omega^{b\nu}\omega^c_\sigma\omega^d_\rho\omega^{e\sigma}\omega^{f\rho}+\omega^b_\sigma\omega^c_\rho\omega^{d\sigma}\omega^{e\rho}\omega^{f\nu}\right).
\label{eq:deltaA-adjacent-source}
\end{equation}
resulting in 
\begin{equation}
  \chorddiagram[nodes={2/red, 3/red}]{6}{1}{1/5, 2/3, 4/6}{} 
  \label{eq:deltaA_adjacent}
\end{equation}
Combining these terms with the six-current contributions in eq.~\eqref{eq:bl-preserving} identifies the contraction pattern of the compensating operator. The six non-connected six-current structures are canceled by the cyclic variation of the compensating $\mc^6$ operator, fixing its relative coefficient to $-1$.

Therefore, at linear order in $C$, by subtracting the operator corresponding to this diagram, we obtain an operator with all multiplicity HZ, for our example:
\begin{equation}
    \chorddiagram{4}{1}{1/3, 2/4}{1/2}  -   \chorddiagram{6}{1}{1/2, 3/5, 4/6}{}
\end{equation}
At higher orders in the Wilson coefficient $C$, further corrections are required. These can be obtained by iteratively substituting $\mathcal{E}_\omega$ and recasting the resulting equations into block-shuffle-preserving form. In general, this procedure generates an infinite tower of corrections at arbitrarily high orders in $C$, which can be truncated at the order relevant to the desired amplitude calculation\footnote{Since these higher-order momentum corrections depend on $\mathcal{E}_\omega$, they also depend on all additional interactions involving adjacent contractions introduced into the theory that contribute at the order under consideration.}.

We now argue that such a completion always exists\footnote{Note that generically such a completion will not be unique -- adding (linear combinations of) terms with full HZ-compatibility will still result in a valid completion.}. Upon bringing the EoMs in the block-shuffle-preserving form, there generally would be some higher point contribution not compatible with HZ left. The part of the EoMs compatible with HZ will also contain the Adler Zero, being implied by the former, hence, the non-compatible contribution also contains the Adler Zero. But any polynomial containing the Adler Zero is an NLSM amplitude, hence we will always be able to subtract this higher-point contribution to complete the original operator.

The example above involves an adjacent $D\cdot D$ contraction. Adjacent $D\cdot\mc$ and $\mc\cdot\mc$ contractions require analogous reductions using the MC identities and, where applicable, the leading-order EoM, with the higher multiplicity completions coming from the covariant derivative commutator.

\subsection{Non-saturated: the story of $n=4$}
As will be shown in the subsequent section, for $D^m\mc^n$ there are examples that show that saturation is not necessary for HZs. This is most apparent for $n=4$, where $s_{13}=s_{24}$ holds identically on shell, and the HZ locus sets both invariants to zero. Hence, for $n=4$ it can be impossible to construct a HZ basis without including some non-saturated diagrams (it is natural to expect that this will also show up for higher $n$ as $m$ increases, but it is not the case for any of the operators we have checked).

As $s_{13}=s_{24} \circeq 0$, a 4-point amplitude vanishes whenever the corresponding chord diagram contains a chord connecting either 1 to 3 or 2 to 4. As attaching a second interaction vertex to the 4-point diagram corresponds vertex-wise to putting one of the legs on-shell which does not change the previous relations. Hence, the explicit vanishing occurs whenever the 4-point vertex is crossed diagonally by the splitting. Therefore, when deriving the block shuffle preserving EoMs, we can apply the same completion algorithm as outlined in the previous section to obtain all-order HZ. See the second term of eq.~\eqref{eq:D2o4} for instance.

\section{EFT approach: Hidden Zeros up to ten derivatives}
\label{sec:p8}
We now classify the independent HZ-compatible single-trace directions through $\mathcal O(p^{10})$ and give explicit representative combinations through $\mathcal O(p^8)$. The counting uses the joint HZ restrictions on the leading contact amplitudes, together with the higher-multiplicity compatibility of the corresponding operator constructions. The operator tables, associated chord diagrams, and leading contact amplitudes are collected in appendix~\ref{sec:contact-amplitudes}, together with their relations to the Lagrangian basis of ref.~\cite{Kampf:2021jvf}.

\paragraph{$\mathcal O(p^4)$:} there are two inequivalent $\mc^4$ structures, shown in eq.~\eqref{w4}, one of which is HZ-compatible.

\paragraph{$\mathcal O(p^6)$:} Two of the five inequivalent $\mc^6$ structures in eq.~\eqref{w4andw6} are HZ-compatible. The $D^2\mc^4$ sector provides two further independent directions, for which we choose the following representatives:
\begin{equation}
  \begin{gathered}
    \chorddiagram{4}{1}{1/3, 2/4}{1/3},\quad
    \chorddiagram{4}{1}{1/2, 3/4}{1/3}
    -\chorddiagram{6}{1}{1/2, 3/6, 4/5}{}
    +\frac{2}{3}\chorddiagram{6}{1}{1/2, 3/4, 5/6}{}.
  \end{gathered}
  \label{eq:D2o4}
\end{equation}
Both $D^2\mc^4$ representatives have vanishing four-point partial amplitudes on the HZ locus due to four-point kinematics. At higher multiplicities, the first is HZ-compatible on its own, whereas the second is accompanied by the $\mc^6$ completion displayed in eq.~\eqref{eq:D2o4}. The choice of representatives is not unique. In particular, the adjacent-contraction operator used in eq.~\eqref{eq:d2o4nonhz} is not an additional EFT-independent direction, but is related to the basis chosen here by EFT operator reduction. It was chosen there in section~\ref{sec:adjacent} for its simplicity in illustrating the completion mechanism, whereas here we favor representatives with fewer adjacent contractions to reduce the need for completions. Together with the two HZ-compatible $\mc^6$ structures, these give four independent HZ-compatible directions at $\mathcal O(p^6)$.
\enlargethispage{10pt}
\paragraph{$\mathcal O(p^8)$:} there are 17 inequivalent $\omega^8$ operators, six of which are connected and hence HZ-compatible (Table~\ref{tab:c08} in appendix~\ref{app:B_2}). Among the 22 independent $D^2\mc^6$ operators, we identify 9 HZ-compatible directions in the basis used here (Table~\ref{tab:c26})\footnote{In the list from Table \ref{tab:c26}, we find an example showing that saturation is not necessary for HZs in the form of $c_{2,6,19}$
$$c_{2,6,19} = 	\chorddiagram{6}{1}{1/3, 2/6, 4/5}{1/5}  + \text{mirror}.$$
which has a six-point HZ despite not satisfying the saturation condition, naïvely failing the $(1\to 3)$ splitting. However, we need not include it in our HZ basis, as it can be written as a linear combination of other terms in the basis, hence it does not affect our counting or conclusions.
}. Their generalized chord diagrams are
\begin{align*}
& \chorddiagram{6}{1}{1/4, 2/5, 3/6}{4/6}
&& \chorddiagram{6}{1}{1/4, 2/6, 3/5}{4/6} + \text{mirror}
&& \chorddiagram{6}{1}{1/3, 2/5, 4/6}{3/6} + \text{mirror}
\\[0.5cm]
& \chorddiagram{6}{1}{1/4, 2/5, 3/6}{3/6}
&& \chorddiagram{6}{1}{1/5, 2/4, 3/6}{3/6}
&& \chorddiagram{6}{1}{1/4, 2/6, 3/5}{3/5}
\\[0.5cm]
& \chorddiagram{6}{1}{1/3, 2/6}{1/4, 1/5}
&& \chorddiagram{6}{1}{1/3, 2/6}{1/4, 2/5}
&& \chorddiagram{6}{1}{1/3, 2/6}{1/5, 2/4}
\end{align*}
Finally, there are three independent $D^4\mc^4$ directions (Table~\ref{tab:c44}). One is HZ-compatible without modification, while another admits a completion of the type discussed in section~\ref{sec:adjacent}. The corresponding representatives are
\begin{equation}
  \begin{array}{cc}
    \chorddiagram{4}{1}{1/3, 2/4}{1/3, 2/4}\\ \vspace{0.5cm}
    \chorddiagram{4}{1}{1/3, 2/4}{1/2, 3/4}\quad - \quad2\, \chorddiagram{6}{1}{1/5, 2/3, 4/6}{6/5} \quad+ \quad\chorddiagram{8}{1}{2/3, 1/5, 4/8, 6/7}{}
  \end{array}
  \label{eq:D4o4}
\end{equation}
We therefore have a total of 17 operators at $\mathcal{O}(p^8)$ out of a total of 42. We have verified by an explicit calculation that there are no additional linear combinations that have HZ.

\begin{table}
\begin{center}
\begin{tabular}{ |c|c|c| }
\hline
$D^m \mc^n$ & HZs & Total \\
\hline
\hline
$\mc^4$ & 1 & 2 \\
\hline
$D^2 \mc^4$ & 2 & 2 \\
$\mc^6$ & 2 & 5 \\
\hline
$D^4 \mc^4$ & 2 & 3 \\
$D^2 \mc^6$ & 9 & 22 \\
$\mc^8$ & 6 & 17 \\
\hline
$D^6 \mc^4$ & 3 & 3 \\
$D^4 \mc^6$ & 35 & 71 \\
$D^2 \mc^8$ & 92 & 255 \\
$\mc^{10}$ & 25 & 79 \\
\hline
\end{tabular}
\caption{Numbers of independent single-trace $D^m\mc^n$ operators~\cite{Bijnens:2019eze,Dai:2020cpk} and dimensions of their HZ-compatible subspaces through $O(p^{10})$ in generic spacetime dimension. This list was checked to be complete by checking the null space on the corresponding loci.}\label{tab:Domega}
\end{center}
\end{table}

\paragraph{$\mathcal O(p^{10})$:} Table~\ref{tab:Domega} gives a total of 155 HZ-compatible directions among the 408 independent single-trace soft blocks. Explicit representatives of the HZ-compatible operators, together with their generalized chord diagrams and lowest-multiplicity contact amplitudes, are collected in the tables~\ref{tab:c10}--\ref{tab:c64} in appendix~\ref{app:B_3}.

\section{Discussion and conclusion}
\label{sec:discussion}
We have investigated the preservation of HZs at arbitrary tree multiplicity in higher-derivative single-trace NLSM amplitudes, building on the covariant formulation of the leading-order theory~\cite{Li:2024bwq}. Within this framework, we have classified the independent higher-derivative EFT operators, whose Lorentz-contraction structures are captured by (generalized) chord diagrams, compatible with HZs through $\mathcal O(p^{10})$.

For parity-even operators built solely from broken MC currents, denoted by $\mc^n$, we have proven that connected chord diagrams preserve all types of HZs at arbitrary tree multiplicity and to all orders in their Wilson coefficients, and conjectured that the converse also holds. For parity-even operators containing explicit covariant derivatives, denoted by $D^m\mc^n$ with $m\neq0$, generalized chord diagrams distinguish non-adjacent contraction structures between covariant derivatives from those with adjacent ones. Saturated generalized chord diagrams with the former provide a class of HZ-compatible interactions, while saturated generalized chord diagrams with the latter can require additional compensating operators (completion). Additionally, as the number of chords increases, we identify some generalized chord diagrams that can be completed without being saturated, particularly for $n=4$.

Such completions can involve successive corrections at higher orders in the Wilson coefficients, arising from multiple insertions of the same deformation or mixed insertions of different deformations. For an operator $D^{m_\Gamma}\mc^{n_\Gamma}$ with derivative order $d_\Gamma=m_\Gamma+n_\Gamma$ and Wilson coefficient $C_\Gamma$, the possible corrections can be organized into an infinite hierarchy of the schematic form
\begin{equation*}
\begin{aligned}
\mathcal O(C_\Gamma):\quad &D^{m_\Gamma}\mc^{n_\Gamma}\longrightarrow D^{m_\Gamma-2}\mc^{n_\Gamma+2}\longrightarrow\cdots\longrightarrow\mc^{d_\Gamma},\\
\mathcal O(C_\Gamma^2):\quad &D^{m_{\Gamma\Gamma}}\mc^{n_{\Gamma\Gamma}}\longrightarrow D^{m_{\Gamma\Gamma}-2}\mc^{n_{\Gamma\Gamma}+2}\longrightarrow\cdots\longrightarrow\mc^{2d_\Gamma-2},\\
\mathcal O(C_\Gamma C_\Lambda):\quad &D^{m_{\Gamma\Lambda}}\mc^{n_{\Gamma\Lambda}}\longrightarrow
D^{m_{\Gamma\Lambda}-2}\mc^{n_{\Gamma\Lambda}+2}\longrightarrow\cdots\longrightarrow\mc^{d_\Gamma+d_\Lambda-2},\\
&\vdots\\[-2pt]
\mathcal O\left(\prod_\Gamma C_\Gamma^{r_\Gamma}\right):\quad &D^{m_{\boldsymbol r}}\mc^{n_{\boldsymbol r}}\longrightarrow
D^{m_{\boldsymbol r}-2}\mc^{n_{\boldsymbol r}+2}\longrightarrow\cdots\longrightarrow\mc^{d_{\boldsymbol r}},
\end{aligned}
\end{equation*}
where $\boldsymbol r=(r_\Gamma)$ specifies the powers of the Wilson coefficients, and $d_{\boldsymbol r}=m_{\boldsymbol r}+n_{\boldsymbol r}=2+\sum_\Gamma r_\Gamma(d_\Gamma-2)$. The arrows indicate possible compensating operators at fixed order in the Wilson coefficients, with two covariant derivatives replaced by two broken MC currents. This completion procedure can be extended to higher orders, including mixed Wilson-coefficient sectors, subject to the corresponding HZ constraints. While we were unable to neatly package these completion towers, their proportionality to the EoMs suggests that perhaps this could be achieved in the form of operators proportional to the EoMs (corresponding to generalized chord diagrams where a chord has the same start and end-point), which are not used in the construction of a basis.

The counting of HZ-compatible operators presents a separate combinatorial problem. Our results for the $\mc^n$ sector extend the enumeration of connected chord diagrams, previously studied under cyclic symmetry in ref.~\cite{stoimenow_number_2000}, to the dihedral equivalence appropriate for the Hermitian single-trace EFT operators considered here. Finding a closed counting formula for the connected dihedral classes would extend the results beyond the orders accessible by explicit enumeration. The EFT classification also depends on spacetime dimension. Our analysis assumes generic dimension, whereas additional Gram determinant identities in lower dimensions can change the independent operator space and the rank of the HZ constraints. 

The counting of six-point amplitudes satisfying HZs was previously studied in ref.~\cite{Bartsch:2024amu}, where the authors determined the number of HZ-compatible six-point amplitudes up to $\mathcal{O}(p^{14})$. Up to $\mathcal{O}(p^{10})$, we confirm these results at six-point and generalize them to arbitrary multiplicities.

In addition to their use for HZ counting, the calculation techniques introduced in this paper, particularly as part of section \ref{sec:p8} and appendix \ref{sec:contact-amplitudes}, can be used in the study of higher orders of the NLSM in general. By using chord diagrams and the simple amplitude correspondence (and adapting the approach to the multitrace sector), generating soft blocks and relating them to given operators becomes a trivial exercise -- greatly simplifying the task of obtaining higher orders of the Lagrangian. 

Several further questions arise. One is whether the factorisation of leading-order NLSM amplitudes in terms of lower-point extended amplitudes~\cite{Li:2024bwq} applies to the higher-derivative interactions identified here. In particular, this requires understanding how the extended amplitudes are modified and whether higher-derivative contact terms obstruct analogous splitting relations. Besides, since BCJ relations imply HZs~\cite{Bartsch:2024amu}, we may ask which HZ-compatible operators also admit local colour-kinematics representations consistent with physical factorization, and whether their double copies retain corresponding zeros. An extension of the covariant approach to loop amplitudes would also be of interest, particularly in determining whether HZs can survive integration and renormalisation, beyond the structures already identified at the level of one-loop surface integrands~\cite{Backus:2025hpn}. Furthermore, the NLSM is not the only theory where partial ordered amplitudes can be defined, leading to the natural question of whether the chord diagrammatic approach is also appropriate in other situations, particularly in Yang-Mills theory.

Although there are limited phenomenological applications of these results, due to the unphysical assumptions required for the study of HZs for pions (generic $N_f$ and $D$, in addition to the physical impossibility of the kinematic loci), having a better understanding of HZs gives a better understanding of the structure of amplitudes, one of the most important objects in modern physics. Additionally, knowing a region of the kinematic space where certain amplitudes vanish can serve as a way to more precisely probe the physics generated by the operators which do not vanish on the corresponding loci.

\section{Acknowledgments}
We thank Tom\'a\v{s} Brauner, Karol Kampf, Marcello Seri, and Sebastian Tabara for interesting discussions and useful feedback. T.W.\ is supported by the China Scholarship Council.

\appendix

\section{Derivation of deformed equations of motion}
\label{app:A}
We derive the contribution of a single orientation of the pure $\omega^n$ deformation~\eqref{eq:omen-term} to the covariant EoMs. For an operator without explicit covariant derivatives, the constrained variation $\delta\mc_\mu^a=D_\mu\epsilon^a$ gives $\delta\mathcal O_\Gamma=P_\Gamma^{a\rho}D_\rho\epsilon^a$, where
\begin{equation}
\label{eq:P-def}
P_\Gamma^{a\rho}\equiv\frac{\partial\mathcal O_\Gamma}{\partial\mc_\rho^a}=\sum_{r=1}^{n}P_{\Gamma,(r)}^{a\rho}.
\end{equation}
The contribution from varying the $r$-th current is
\begin{equation}
\label{eq:P-slot}
P_{\Gamma,(r)}^{a\rho}\equiv\braket{1\cdots(r-1)\,a\,(r+1)\cdots n}\eta_\Gamma^{\mu_1\cdots\mu_{r-1}\rho\mu_{r+1}\cdots\mu_n}\prod_{\ell\neq r}\mc_{\mu_\ell}^{a_\ell}.
\end{equation}
Integrating by parts and combining this variation with that of the two-derivative Lagrangian gives the deformed primary EoM,
\begin{equation}
\label{eq:E-HD}
D_\rho\mc^{a\rho}=-C_\Gamma D_\rho P_\Gamma^{a\rho}.
\end{equation}

Substituting eq.~\eqref{eq:E-HD} into the geometric identities~\eqref{eq:eom} and~\eqref{eq:gluon-eom}, we obtain the corresponding second-order equations,
\begin{align}
\label{eq:secondary-HD-omega}
(\mathcal E_{\mc})_\mu^a&=-C_\Gamma D_\mu D_\rho P_\Gamma^{a\rho},\\
\label{eq:secondary-HD-A}
(\mathcal E_A)_\mu^\alpha&=-C_\Gamma f^\alpha_{ab}(D_\rho P_\Gamma^{a\rho})\mc_\mu^b.
\end{align}
For the broken-current equation~\eqref{eq:secondary-HD-omega}, it is useful to make the root-index-preserving structure explicit, with the distinguished Lorentz index $\mu$ carried by a broken MC current. Using the MC identity~\eqref{eq:mc-equation}, we define
\begin{equation}
\label{eq:R-expanded}
R_{\Gamma,\mu}^{a\rho}\equiv D_\mu P_\Gamma^{a\rho}=\sum_{r=1}^{n}\braket{1\cdots(r-1)\,a\,(r+1)\cdots n}\eta_\Gamma^{\mu_1\cdots\mu_{r-1}\rho\mu_{r+1}\cdots\mu_n}\sum_{\substack{i=1\\i\neq r}}^{n}(D_{\mu_i}\mc_\mu^{a_i})\prod_{\substack{\ell=1\\\ell\neq r,i}}^{n}\mc_{\mu_\ell}^{a_\ell}.
\end{equation}
Commuting the covariant derivatives in eq.~\eqref{eq:secondary-HD-omega} and using $[D_\mu,D_\rho]X^a=-f^a_{\alpha b}F_{\mu\rho}^\alpha X^b$, together with $F_{\mu\rho}^\alpha=f^\alpha_{de}\mc_\mu^d\mc_\rho^e$, gives
\begin{equation}
\label{eq:omega-HD-root-preserving}
(\mathcal E_{\mc})_\mu^a=-C_\Gamma D_\rho R_{\Gamma,\mu}^{a\rho}+C_\Gamma f^a_{\alpha c}f^\alpha_{de}\mc_\mu^d\mc_\rho^eP_\Gamma^{c\rho}.
\end{equation}
The first term contains the covariant derivatives of the current products, while the second arises from the commutator of covariant derivatives.

We now project eq.~\eqref{eq:omega-HD-root-preserving} onto a fixed cyclic ordering of the pion indices. When the $r$-th current is varied, trace cyclicity allows us to move that slot to the root position. We denote the resulting relabelled matching by $\Gamma_{(r)}$ and introduce
\begin{align}
\label{eq:P-fixed-app}
\mathcal P_\Gamma^\rho(2,\ldots,n)&\equiv\sum_{r=1}^{n}\eta_{\Gamma_{(r)}}^{\rho\nu_2\cdots\nu_n}\prod_{\ell=2}^{n}\mc_{\nu_\ell}^{a_\ell},\\
\label{eq:R-fixed}
\mathcal R_{\Gamma,\mu}^\rho(2,\ldots,n)&\equiv\sum_{r=1}^{n}\eta_{\Gamma_{(r)}}^{\rho\nu_2\cdots\nu_n}\sum_{i=2}^{n}(D_{\nu_i}\mc_\mu^{a_i})\prod_{\substack{\ell=2\\\ell\neq i}}^{n}\mc_{\nu_\ell}^{a_\ell}.
\end{align}
The contributions to the fixed cyclic ordering are then
\begin{equation}
\left.P_\Gamma^{a_1\rho}\right|_{(1,\ldots,n)}=\braket{12\cdots n}\mathcal P_\Gamma^\rho(2,\ldots,n),\qquad \left.R_{\Gamma,\mu}^{a_1\rho}\right|_{(1,\ldots,n)}=\braket{12\cdots n}\mathcal R_{\Gamma,\mu}^\rho(2,\ldots,n).
\end{equation}
The same notation will be used for other ordered sets of pion labels, with the matching tensors relabelled accordingly.

To express the curvature term in the same trace basis, we use
\begin{equation}
\label{eq:ff-trace}
f^{a_1}_{\alpha c}f^\alpha_{de}\braket{cB}=-\braket{1deB}+\braket{1edB}+\braket{1Bde}-\braket{1Bed},
\end{equation}
where $B$ denotes an ordered word of broken indices. We also define
\begin{equation}
\label{eq:Xi-def}
\Xi_{\mu\rho}(i,j)\equiv\mc_\mu^{a_i}\mc_\rho^{a_j}-\mc_\mu^{a_j}\mc_\rho^{a_i}.
\end{equation}
Combining these expressions, the contribution to the broken-current equation at the indicated cyclic orderings becomes
\begin{align}
\label{eq:omega-HD-iterative}
(\mathcal E_{\mc})_\mu^{a_1}={}&-C_\Gamma\braket{12\cdots n}D_\rho\mathcal R_{\Gamma,\mu}^{\rho}(2,\ldots,n)\nonumber\\
&+C_\Gamma\braket{12\cdots(n+2)}\Big[-\Xi_{\mu\rho}(2,3)\mathcal P_\Gamma^\rho(4,\ldots,n+2)+\Xi_{\mu\rho}(n+1,n+2)\mathcal P_\Gamma^\rho(2,\ldots,n)\Big].
\end{align}
The first term contains the $n$-current contribution, while the curvature commutator generates the $(n+2)$-current terms. The two-derivative contributions remain implicit in the covariant left-hand side of eq.~\eqref{eq:eom}. The corresponding composite-$A$ equation follows from eq.~\eqref{eq:secondary-HD-A}; its explicit fixed-order expansion is not needed here. As in the two-derivative theory, composite-$A$ currents dress off-route subcurrents, while the splitting route retains the distinguished Lorentz index on broken-current propagators.

\section{Hidden Zeros from contact amplitudes}
\label{sec:contact-amplitudes}
Before beginning the enumeration of chord diagrams and amplitudes, it is worth discussing a quick way of computing $n$-point contact amplitudes directly from a given operator (with $n$ representing the power of  $\omega$) in the given operator. Firstly, when only considering $n$-point contact contributions, covariant derivatives are equivalent to spacetime derivatives, making it much easier to compute this contribution to the EoMs. Another computational trick we can employ is with regards to the different permutation of $\eta_\Gamma$ in the EoMs. These solely correspond to choosing a different starting $\omega$ when applying the variational principle. Since we know that the partial amplitude must have cyclic symmetry, we can account for the different permutations by simply computing a contribution from one of them and then symmetrizing the result under $Z_n$. Furthermore, some operators consist of two different terms that are mirror images of one another; we need to only consider one of them if instead of symmetrizing under $Z_n$ we symmetrize under $D_n$ (we cannot symmetrize everything under $D_n$ as that would lead to an extra factor of 2 for the already mirror symmetric amplitudes).

The list of representative operators, in the basis introduced by \cite{Bijnens:2019eze} (labeled as $c_{i,j,\mathfrak{k}}$ with $i$ the number of covariant derivatives, $j$ the number of $\mc$, and $\mathfrak{k}$ giving the index in the labeling of ref. \cite{Kampf:2021jvf}, where possible; $h_{i,j,\mathfrak{k}}$ follows the same convention, with the last index chosen arbitrarily), of $\mathcal{O}(p^6)$, $\mathcal{O}(p^8)$ and $\mathcal{O}(p^{10})$, together with their lowest multiplicity amplitudes, (generalized) chord diagram representation and HZ compatibility is given in Tables \ref{tab:c06}--\ref{tab:c64}. In these tables, ``No'' indicates failure to satisfy at least one required HZ condition; ``\textcolor{red}{Full}'' indicates that the operator preserves all types of HZs at arbitrary multiplicity and to all orders in its Wilson coefficient, without further modification; and ``\textcolor{blue}{Completion}'' indicates that suitable compensating operators are required to restore the HZ conditions order by order in the Wilson coefficient. $M+Z_n$ and $M+D_n$ denote sums of a contact monomial $M$ over cyclic and dihedral permutations, respectively, with multiplicities retained.

\subsection{Hidden Zero operators at $\mathcal{O}(p^6)$}\label{app:B_1}
\begingroup
\small
\setlength{\tabcolsep}{2pt}
\setlength{\LTcapwidth}{\textwidth}
\begin{longtable}{|m{0.07\textwidth}|m{0.37\textwidth}|m{0.2\textwidth}|m{0.17\textwidth}|m{0.13\textwidth}|}
\hline
Label & Operator & Amplitude & Chord & HZ \\
\hline\hline
\endfirsthead
\hline
Label & Operator & Amplitude & Chord & HZ \\
\hline\hline
\endhead
\hline
\endfoot
\hline
\caption{Chord diagrams, six-point contact amplitudes, and HZ-compatibility for the five dihedrally inequivalent $\omega^6$ operators. There are 2 \textcolor{red}{Full} directions.}\label{tab:c06}\\
\endlastfoot
$c_{0,6,3}$ & $\omega^a_\mu \omega^{b \mu} \omega^c_\nu \omega^{d\nu} \omega^{e}_\rho \omega^{f\rho} $ & $s_{12}s_{34}s_{56}+Z_6$ & \chorddiagram{6}{0.4}{1/2, 3/4, 5/6}{} & No \\
\hline
	$c_{0,6,4}$ & $\omega^a_\mu \omega^{b \mu} \omega^c_\nu \omega^d_\rho \omega^{e\nu} \omega^{f \rho} $ & $s_{12}s_{35}s_{46}+Z_6$ & \chorddiagram{6}{0.4}{1/2, 3/5, 4/6}{}& No \\
\hline 
	$c_{0,6,5}$ & $\omega^a_\mu \omega^{b\mu} \omega^c_\nu \omega^d_\rho \omega^{e\rho} \omega^{f\nu} $ & $s_{12}s_{36}s_{45}+Z_6$ & \chorddiagram{6}{0.4}{1/2, 3/6, 4/5}{}& No \\
\hline 
	$c_{0,6,6}$ & $\omega^a_\mu  \omega^b_\nu \omega^{c\mu} \omega^d_\rho \omega^{e\nu} \omega^{f\rho}$ & $s_{13}s_{25}s_{46}+Z_6$ & \chorddiagram{6}{0.4}{1/3, 2/5, 4/6}{}& \textcolor{red}{Full} \\
\hline 
	$c_{0,6,7}$ & $\omega^a_\mu  \omega^b_\nu \omega^c_\rho \omega^{d\mu} \omega^{e\nu} \omega^{f \rho}$ & $s_{14}s_{25}s_{36}+Z_6$ & \chorddiagram{6}{0.4}{1/4, 2/5, 3/6}{}& \textcolor{red}{Full} \\
\end{longtable}
\endgroup

\begingroup
\small
\setlength{\tabcolsep}{2pt}
\setlength{\LTcapwidth}{\textwidth}
\begin{longtable}{|m{0.07\textwidth}|m{0.37\textwidth}|m{0.2\textwidth}|m{0.17\textwidth}|m{0.13\textwidth}|}
\hline
Label & Operator & Amplitude & Chord & HZ \\
\hline\hline
\endfirsthead
\hline
Label & Operator & Amplitude & Chord & HZ \\
\hline\hline
\endhead
\hline
\endfoot
\hline
\caption{
Generalized chord diagrams, four-point contact amplitudes, and HZ-compatibility for the two EFT-independent $D^2\omega^4$ representatives. There is 1 \textcolor{red}{Full} direction and 1 \textcolor{blue}{Completion}.}\label{tab:c24}\\
\endlastfoot
$c_{2,4,1}$ & $\omega^a_\mu D_\nu \omega^{b \mu} \omega^c_\rho D^\nu \omega^{d\rho}$ & $s_{12}s_{24}s_{34}+Z_4$ & \chorddiagram{4}{0.4}{1/2, 3/4}{2/4} & \textcolor{blue}{Completion} \\
\hline
	$c_{2,4,2}$ & $\omega^a_\mu D_\nu \omega^b_\rho \omega^{c\mu} D^\nu \omega^{d\rho}$ & $s_{13}s_{24}^2+Z_4$ & \chorddiagram{4}{0.4}{1/3, 2/4}{2/4}& \textcolor{red}{Full} \\
\end{longtable}
\endgroup

\subsection{Hidden Zero operators at $\mathcal{O}(p^8)$}\label{app:B_2}
\begingroup
\small
\setlength{\tabcolsep}{2pt}
\setlength{\LTcapwidth}{\textwidth}
\begin{longtable}{|m{0.07\textwidth}|m{0.37\textwidth}|m{0.2\textwidth}|m{0.17\textwidth}|m{0.13\textwidth}|}
\hline
Label & Operator & Amplitude & Chord & HZ \\
\hline\hline
\endfirsthead
\hline
Label & Operator & Amplitude & Chord & HZ \\
\hline\hline
\endhead
\hline
\endfoot
\hline
\caption{Chord diagrams, eight-point amplitudes, and HZ-compatibility for $\omega^8$ operators. There are 6 \textcolor{red}{Full} directions.}\label{tab:c08}\\
\endlastfoot
$c_{0,8,26}$ & $\omega^a_\mu \omega^{b \mu} \omega^c_\nu \omega^{d\nu} \omega^{e}_\rho \omega^{f\rho}  \omega^g_\sigma \omega^{h \sigma}$ & $s_{12}s_{34}s_{56}s_{78} +Z_8$ & \chorddiagram{8}{0.4}{1/2, 3/4, 5/6, 7/8}{} & No \\
\hline
	$c_{0,8,27}$ & $\omega^a_\mu \omega^{b \mu} \omega^c_\nu \omega^{d\nu} \omega^{e}_\rho \omega^{f}_\sigma  \omega^{g\rho} \omega^{h \sigma}$ & $s_{12}s_{34}s_{57}s_{68} +Z_8$ & \chorddiagram{8}{0.4}{1/2, 3/4, 5/7, 6/8}{} & No \\
\hline
	$c_{0,8,28}$ & $\omega^a_\mu \omega^{b \mu} \omega^c_\nu \omega^{d\nu} \omega^{e}_\rho \omega^{f}_\sigma  \omega^{g\sigma} \omega^{h\rho}$ & $s_{12}s_{34}s_{58}s_{67} +Z_8$ & \chorddiagram{8}{0.4}{1/2, 3/4, 5/8, 6/7}{} & No \\
\hline
	$c_{0,8,29}$ & $\omega^a_\mu \omega^{b \mu} \omega^c_\nu \omega^d_\rho \omega^{e \nu} \omega^f_\sigma \omega^{g\rho} \omega^{h\sigma} $ & $s_{12}s_{35}s_{47}s_{68} +Z_8$ & \chorddiagram{8}{0.4}{1/2, 3/5, 4/7, 6/8}{} & No \\
\hline
$c_{0,8,30}$ & $\omega^a_\mu \omega^{b \mu} \omega^c_\nu \omega^{d}_\rho \omega^{e \nu} \omega^{f}_\sigma \omega^{g\sigma} \omega^{h\rho}$ & $s_{12}s_{35}s_{48}s_{67} +Z_8$ & \chorddiagram{8}{0.4}{1/2, 3/5, 6/7, 4/8}{} & No \\
\hline
$c_{0,8,31}$ & $\omega^a_\mu \omega^{b \mu} \omega^c_\nu \omega^d_\rho \omega^e_\sigma \omega^{f\nu} \omega^{g \rho} \omega^{h \sigma}$ & $s_{12}s_{36}s_{47}s_{58} +Z_8$ & \chorddiagram{8}{0.4}{1/2, 3/6, 4/7, 5/8}{} & No \\
\hline
$c_{0,8,32}$ & $\begin{aligned}
    \omega^a_\mu \omega^{b \mu} \omega^c_\nu \omega^d_\rho \omega^e_\sigma \omega^{f\nu} \omega^{g \sigma} \omega^{h\rho}+ \text{mirror}
\end{aligned} $ & $s_{12}s_{36}s_{48}s_{57} +D_8$ & \chorddiagram{8}{0.4}{1/2, 3/6, 4/8, 5/7}{} + mirror & No \\
\hline
$c_{0,8,33}$ & $\omega^a_\mu \omega^{b \mu} \omega^c_\nu \omega^{d}_\rho \omega^e_\sigma \omega^{f \rho} \omega^{g \sigma} \omega^{h\nu}$ & $s_{12}s_{38}s_{46}s_{57} +Z_8$ & \chorddiagram{8}{0.4}{1/2, 3/8, 4/6, 5/7}{} & No \\
\hline
$c_{0,8,34}$ & $\omega^a_\mu \omega^{b \mu} \omega^c_\nu \omega^d_\rho \omega^e_\sigma \omega^{f \sigma} \omega^{g \nu} \omega^{h \rho} $ & $s_{12}s_{37}s_{48}s_{56} +Z_8$ & \chorddiagram{8}{0.4}{1/2, 3/7, 4/8, 5/6}{} & No \\
\hline
$c_{0,8,35}$ & $\omega^a_\mu \omega^{b \mu} \omega^c_\nu \omega^d_\rho \omega^e_\sigma \omega^{f \sigma} \omega^{g \rho} \omega^{h\nu} $ & $s_{12}s_{38}s_{47}s_{56} +Z_8$ & \chorddiagram{8}{0.4}{1/2, 3/8, 4/7, 5/6}{} & No \\
\hline
$c_{0,8,36}$ & $\omega^a_\mu \omega^b_\nu \omega^{c\mu} \omega^{d \nu} \omega^e_\rho \omega^f_\sigma \omega^{g \rho} \omega^{h \sigma}$ & $s_{13}s_{24}s_{57}s_{68} +Z_8$ & \chorddiagram{8}{0.4}{1/3, 2/4, 5/7, 6/8}{} & No \\
\hline
$c_{0,8,37}$ & $\omega^a_\mu \omega^b_\nu \omega^{c\mu} \omega^d_\rho \omega^{e \nu} \omega^f_\sigma \omega^{g \rho} \omega^{h \sigma}$ & $s_{13}s_{25}s_{47}s_{68} +Z_8$ & \chorddiagram{8}{0.4}{1/3, 2/5, 4/7, 6/8}{} & \textcolor{red}{Full} \\
\hline
$c_{0,8,38}$ &  $\omega^a_\mu \omega^b_\nu \omega^{c\mu} \omega^d_\rho \omega^e_\sigma \omega^{f\nu} \omega^{g\rho} \omega^{h \sigma}$ & $s_{13}s_{26}s_{47}s_{58} +Z_8$ & \chorddiagram{8}{0.4}{1/3, 2/6, 4/7, 5/8}{} & \textcolor{red}{Full} \\
\hline
$c_{0,8,39}$ &  $\omega^a_\mu \omega^b_\nu \omega^{c\mu} \omega^d_\rho \omega^e_\sigma \omega^{f \nu} \omega^{g \sigma} \omega^{h \rho}$& $s_{13}s_{26}s_{48}s_{57} +Z_8$ & \chorddiagram{8}{0.4}{1/3, 2/6, 4/8, 5/7}{} & \textcolor{red}{Full} \\
\hline
$c_{0,8,40}$ & $\omega^a_\mu \omega^{b \nu} \omega^c_\rho \omega^{d\mu} \omega^{e \sigma} \omega^f_\nu \omega^{g\rho} \omega^{h\sigma}$ & $s_{14}s_{26}s_{37}s_{58} +Z_8$ & \chorddiagram{8}{0.4}{1/4, 2/6, 3/7, 5/8}{} & \textcolor{red}{Full} \\
\hline
$c_{0,8,41}$ & $\omega^a_\mu \omega^{b \nu} \omega^c_\rho \omega^{d\mu} \omega^{e \sigma} \omega^f_\rho \omega^{g\nu} \omega^{h\sigma}$ & $s_{14}s_{27}s_{36}s_{58} +Z_8$ & \chorddiagram{8}{0.4}{1/4, 2/7, 3/6, 5/8}{} & \textcolor{red}{Full} \\
\hline
$c_{0,8,42}$ & $\omega^a_\mu \omega^{b \nu} \omega^c_\rho \omega^{d\sigma} \omega^{e \mu} \omega^f_\nu \omega^{g\rho} \omega^{h\sigma}$ & $s_{15}s_{26}s_{37}s_{48} +Z_8$ & \chorddiagram{8}{0.4}{1/5, 2/6, 3/7, 4/8}{} & \textcolor{red}{Full} \\
\end{longtable}
\endgroup

\begingroup
\small
\setlength{\tabcolsep}{2pt}
\setlength{\LTcapwidth}{\textwidth}
\begin{longtable}{|m{0.07\textwidth}|m{0.37\textwidth}|m{0.2\textwidth}|m{0.17\textwidth}|m{0.13\textwidth}|}
\hline
Label & Operator & Amplitude & Chord & HZ \\
\hline\hline
\endfirsthead
\hline
Label & Operator & Amplitude & Chord & HZ \\
\hline\hline
\endhead
\hline
\endfoot
\hline
\caption{Generalized chord diagrams, six-point contact amplitudes, and HZ-compatibility for the EFT-independent $D^2\omega^6$ representatives. There are 5 \textcolor{red}{Full} directions and 1 \textcolor{blue}{Completion}. The HZ-compatible operators which are not naturally captured by this basis are discussed separately in eq.~\eqref{eq:h261}}\label{tab:c26}\\
\endlastfoot
$c_{2,6,4}$ & $\omega^a_\mu \omega^{b\mu} \omega^c_\nu D_\rho \omega^d_\sigma \omega^{e \nu} D^\rho \omega^{f \sigma} + \text{mirror} $ & $s_{12}s_{35}s_{46}^2+D_6$ & \chorddiagram{6}{0.4}{1/2, 3/5, 4/6}{4/6} + mirror & No \\
\hline
	$c_{2,6,5}$ & $\omega^a_\mu \omega^{b\nu} \omega^c_\nu \omega^{d \mu} D_\rho \omega^e_\sigma D^\rho \omega^{f \sigma}$ & $s_{14}s_{23}s_{56}^2+Z_6$ & \chorddiagram{6}{0.4}{1/4, 2/3, 5/6}{5/6}& No \\
\hline
	$c_{2,6,6}$ & $\omega^a_\mu \omega^b_\nu \omega^{c \nu} \omega^{d}_\rho D_\sigma \omega^{e\mu} D^\sigma \omega^{f \rho}$ & $s_{15}s_{23}s_{46}s_{56}+Z_6$ & \chorddiagram{6}{0.4}{1/5, 2/3, 4/6}{5/6}& No \\
\hline
	$c_{2,6,7}$ & $\omega^a_\mu \omega^b_\nu \omega^{c\nu} \omega^d_\rho D_\sigma \omega^{e \rho} D^\sigma \omega^{f \mu} $ & $s_{16} s_{23} s_{45} s_{56}+Z_6$ & \chorddiagram{6}{0.4}{1/6, 2/3, 4/5}{5/6}& No \\
\hline
	$c_{2,6,8}$ & $\omega^a_\mu \omega^b_\nu D^\nu \omega^{c \mu} \omega^d_\rho \omega^e_\sigma D^\rho \omega^{f \sigma} + \text{mirror}$ & $s_{13}s_{23}s_{46}s_{56}+D_6$ & \chorddiagram{6}{0.4}{1/3, 4/6}{2/3, 5/6} + mirror & No \\
\hline
	$c_{2,6,9}$ & $\omega^a_\mu \omega^b_\nu D^\nu \omega^c_\rho \omega^{d \rho} \omega^e_\sigma D^\mu \omega^{f\sigma}$ & $s_{16}s_{23}s_{34}s_{56}+Z_6$ & \chorddiagram{6}{0.4}{3/4, 5/6}{1/6, 2/3}& No \\

\hline
	$c_{2,6,10}$ & $\omega^a_\mu \omega^b_\nu D^\nu \omega^c_\rho \omega^d_\sigma \omega^{e\rho} D^\mu \omega^{f\sigma}$ & $s_{16}s_{23}s_{35}s_{46}+Z_6$ & \chorddiagram{6}{0.4}{3/5, 4/6}{1/6, 2/3}& No \\
\hline
	$c_{2,6,11}$ & $\omega^a_\mu \omega^b_\nu \omega^c_\rho D^\mu\omega^{d\nu}\omega^e_\sigma D^\sigma \omega^{f\rho} + \text{mirror}$ & $s_{14}s_{24}s_{36}s_{56}+D_6$ & \chorddiagram{6}{0.4}{2/4, 3/6}{1/4, 5/6} + mirror& No \\
\hline
	$c_{2,6,12}$ & $\omega^a_\mu \omega^b_\nu \omega^c_\rho D^\mu \omega^{d\rho} \omega^e_\sigma D^\nu\omega^{f\sigma} + \text{mirror}$ & $s_{14}s_{26}s_{34}s_{56}+D_6$ & \chorddiagram{6}{0.4}{3/4, 5/6}{1/4, 2/6} + mirror& No \\
\hline
	$c_{2,6,13}$ & $\omega^a_\mu \omega^b_\nu \omega^c_\rho D^\nu \omega^{d\rho} \omega^e_\sigma D^\mu\omega^{f\sigma} + \text{mirror}$ & $s_{16}s_{24}s_{34}s_{56}+D_6$ & \chorddiagram{6}{0.4}{3/4, 5/6}{1/6, 2/4} + mirror& No \\
\hline
	$c_{2,6,14}$ & $\omega^a_\mu \omega^b_\nu \omega^c_\rho \omega^d_\sigma D^\mu \omega^{e\sigma} D^\nu\omega^{f \rho} + \text{mirror}$ & $s_{15}s_{26}s_{36}s_{45}+D_6$ & \chorddiagram{6}{0.4}{3/6, 4/5}{1/5, 2/6} + mirror& No \\

\hline
	$c_{2,6,15}$ & $\omega^a_\mu \omega^b_\nu \omega^c_\rho \omega^d_\sigma D^\nu \omega^{e \sigma} D^\mu \omega^{f\rho}$ & $s_{16}s_{25}s_{36}s_{45}+Z_6$ & \chorddiagram{6}{0.4}{3/6, 4/5}{1/6, 2/5}& No \\
\hline
	$c_{2,6,16}$ & $\omega^a_\mu \omega^b_\nu \omega^c_\rho \omega^d_\sigma D^\rho \omega^{e\sigma} D^\mu\omega^{f \nu}$ & $s_{16}s_{26}s_{35}s_{45}+Z_6$ & \chorddiagram{6}{0.4}{2/6, 4/5}{1/6, 3/5}& No \\
\hline
	$c_{2,6,17}$ & $\omega^a_\mu \omega^b_\nu \omega^c_\rho D_\sigma \omega^{d\mu} \omega^{e \nu} D^\sigma \omega^{f \rho}$ & $s_{14}s_{25}s_{36}s_{46}+Z_6$ & \chorddiagram{6}{0.4}{1/4, 2/5, 3/6}{4/6}&  \textcolor{red}{Full}\\
\hline
	$c_{2,6,18}$ & $\omega^a_\mu \omega^b_\nu \omega^c_\rho D_\sigma \omega^{d\mu} \omega^{e\rho} D^\sigma \omega^{f\nu} + \text{mirror}$ & $s_{14}s_{26}s_{35}s_{46}+D_6$ & \chorddiagram{6}{0.4}{1/4, 2/6, 3/5}{4/6} + mirror&  \textcolor{red}{Full}\\
\hline
	$c_{2,6,19}$ & $\omega^a_\mu \omega^b_\nu \omega^c_\rho D_\sigma \omega^{d \nu} \omega^{e\rho} D^\sigma \omega^{f\mu} + \text{mirror}$ & $s_{16}s_{24}s_{35}s_{46}+D_6$ & \chorddiagram{6}{0.4}{1/6, 2/4, 3/5}{4/6} + mirror & \textcolor{blue}{Completion} \\
\hline
	$c_{2,6,20}$ & $\omega^a_\mu \omega^b_\nu \omega^c_\rho D_\sigma \omega^{d \rho} \omega^{e \nu} D^\sigma \omega^{f \mu}$ & $s_{16}s_{25}s_{34}s_{46}+Z_6$ & \chorddiagram{6}{0.4}{1/6, 2/5, 3/4}{4/6}& No \\
\hline 
	$c_{2,6,21}$ & $\omega^a_\mu \omega^b_\nu D_\rho \omega^{c\mu} \omega^{d \nu} \omega^e_\sigma D^\rho \omega^{f \sigma} + \text{mirror}$ & $s_{13}s_{24}s_{36}s_{56}+D_6$ & \chorddiagram{6}{0.4}{1/3, 2/4, 5/6}{3/6} + mirror& No \\
\hline 
	$c_{2,6,22}$ & $\omega^a_\mu \omega^b_\nu D_\rho \omega^{c\mu} \omega^d_\sigma \omega^{e \nu} D^\rho \omega^{f \sigma} + \text{mirror}$ & $s_{13}s_{25}s_{36}s_{46}+D_6$ & \chorddiagram{6}{0.4}{1/3, 2/5, 4/6}{3/6} + mirror& \textcolor{red}{Full}\\
\hline 
	$c_{2,6,23}$ & $\omega^a_\mu \omega^b_\nu D_\rho \omega^{c\nu} \omega^{d\mu} \omega^e_\sigma D^\rho \omega^{f\sigma} + \text{mirror}$ & $s_{14}s_{23}s_{36}s_{56}+D_6$ & \chorddiagram{6}{0.4}{1/4, 2/3, 5/6}{3/6} + mirror& No \\
\hline 
	$c_{2,6,24}$ & $\omega^a_\mu \omega^b_\nu D_\rho \omega^c_\sigma \omega^{d\mu} \omega^{e \nu} D^\rho \omega^{f\sigma}$ & $s_{14}s_{25}s_{36}^2+Z_6$ & \chorddiagram{6}{0.4}{1/4, 2/5, 3/6}{3/6}& \textcolor{red}{Full}\\
\hline 
	$c_{2,6,25}$ & $\omega^a_\mu \omega^b_\nu D_\rho \omega^c_\sigma \omega^{d\nu} \omega^{e \mu} D^\rho \omega^{f\sigma}$ & $s_{15}s_{24}s_{36}^2+Z_6$ & \chorddiagram{6}{0.4}{1/5, 2/4, 3/6}{3/6}& \textcolor{red}{Full} \\
\end{longtable}
\endgroup

\begingroup
\small
\setlength{\tabcolsep}{2pt}
\setlength{\LTcapwidth}{\textwidth}
\begin{longtable}{|m{0.07\textwidth}|m{0.37\textwidth}|m{0.2\textwidth}|m{0.17\textwidth}|m{0.13\textwidth}|}
\hline
Label & Operator & Amplitude & Chord & HZ \\
\hline\hline
\endfirsthead
\hline
Label & Operator & Amplitude & Chord & HZ \\
\hline\hline
\endhead
\hline
\endfoot
\hline
\caption{Generalized chord diagrams,
four-point contact amplitudes, and HZ-compatibility for independent $D^4\omega^4$ operators. There is 1 \textcolor{red}{Full} direction and 1 \textcolor{blue}{Completion}.}\label{tab:c44}\\
\endlastfoot
$c_{4,4,1}$ & $D_\mu\omega^a_\nu D_\rho \omega^{b\nu} D^\rho \omega^{c}_\sigma D^\mu\omega^{d\sigma} $ & $s_{12}s_{23}s_{34}s_{14}+Z_4$ & \chorddiagram{4}{0.4}{1/2, 3/4}{1/4, 2/3} & No \\
\hline
	$c_{4,4,2}$ & $D_\nu \omega^a_\mu D^\nu \omega^b_\rho D_\sigma \omega^{c \mu} D^\sigma\omega^{d \rho}$ & $s_{13}s_{24}s_{12}s_{34}+Z_4$ & \chorddiagram{4}{0.4}{1/3, 2/4}{1/2, 3/4}& \textcolor{blue}{Completion} \\
\hline
	$c_{4,4,3}$ & $D_\nu\omega^a_\mu D_\rho\omega^b_\sigma D^\nu\omega^{c\mu} D^\rho \omega^{d\sigma}$ & $s_{13}^2 s_{24}^2+Z_4$ & \chorddiagram{4}{0.4}{1/3, 2/4}{1/3, 2/4}& \textcolor{red}{Full} \\
\end{longtable}
\endgroup

We introduce four alternative $D^2\mc^6$ representatives: three supply additional HZ-compatible directions, while $h_{2,6,4}$ replaces $c_{2,6,19}$ in the chosen basis. This choice is not unique and is made to minimize the number of adjacent contractions. These are given by the following linear combinations
\begin{equation*}
\begin{aligned}
h_{2,6,1}\simeq{}& \frac12(-c_{2,6,11}+c_{2,6,12}+c_{2,6,14}-c_{2,6,22}-c_{2,6,23}+c_{2,6,24}+c_{2,6,25})-c_{2,6,15}+c_{2,6,17}\\
&+c_{2,6,20}+c_{0,8,29}-\frac12c_{0,8,32}-2c_{0,8,37}+c_{0,8,38}+c_{0,8,39}-c_{0,8,40}+c_{0,8,41},\\[3pt]
h_{2,6,2}\simeq{}& \frac12(-c_{2,6,14}-c_{2,6,18}-c_{2,6,21}+c_{2,6,22}-c_{2,6,23}+c_{2,6,24})\\
&-c_{2,6,15}+2c_{2,6,17}-c_{0,8,37}+c_{0,8,38}-c_{0,8,39}+c_{0,8,40}+c_{0,8,41}-c_{0,8,42},\\[3pt]
h_{2,6,3}\simeq{}& \frac12(-c_{2,6,22}+c_{2,6,23}-c_{2,6,24})+c_{2,6,15}-2c_{2,6,17}+c_{0,8,37}-c_{0,8,41},\\[3pt]
h_{2,6,4}\simeq{}& \frac14(c_{2,6,14}+c_{2,6,18}+c_{2,6,21}-c_{2,6,22}+c_{2,6,23}-c_{2,6,24})+\frac12(c_{2,6,15}-c_{2,6,19})\\
&-c_{2,6,17}+\frac12(c_{0,8,37}-c_{0,8,38}+c_{0,8,39}-c_{0,8,40}-c_{0,8,41}+c_{0,8,42}).
\end{aligned}
\end{equation*}
and correspond to the diagrams
\begin{equation}
    \begin{aligned}
        h_{2,6,1} &= \chorddiagram{6}{1}{1/4, 2/6, 3/5}{3/5},\quad&
        h_{2,6,2} &= \chorddiagram{6}{1}{1/3, 2/6}{1/4, 1/5}
        \\
        h_{2,6,3} &= \chorddiagram{6}{1}{1/3, 2/6}{1/4, 2/5},\quad&
        h_{2,6,4} &= \chorddiagram{6}{1}{1/3, 2/6}{1/5, 2/4}.
    \end{aligned}\label{eq:h261}
\end{equation}

\subsection{Hidden Zero operators at $\mathcal{O}(p^{10})$}\label{app:B_3}
\begingroup
\setlength{\tabcolsep}{2pt}
\setlength{\LTcapwidth}{\textwidth}
\begin{longtable}{|m{0.07\textwidth}|m{0.37\textwidth}|m{0.2\textwidth}|m{0.17\textwidth}|m{0.13\textwidth}|}
\hline
Label & Operator & Amplitude & Chord & HZ \\
\hline\hline
\endfirsthead
\hline
Label & Operator & Amplitude & Chord & HZ \\
\hline\hline
\endhead
\hline
\endfoot
\hline
\caption{Chord diagrams and ten-point contact amplitudes for $25$ independent HZ-compatible $\omega^{10}$ representatives. All are \textcolor{red}{Full}.}\label{tab:c10}\\
\endlastfoot
{\footnotesize $h_{0,10,1}$} & $
\omega^{a}_{\mu} \omega^{b}_{\nu} \omega^{c \mu} \omega^{d}_{\rho} \omega^{e \nu}  \omega^{f}_{\sigma} \omega^{g \rho} \omega^{h}_{\lambda} \omega^{i \sigma} \omega^{j \lambda}
$ & $s_{13}s_{25}s_{47} s_{69}s_{8,10}+Z_{10}$ & \chorddiagram{10}{0.35}{1/3,2/5,4/7,6/9,8/10}{} & \textcolor{red}{Full} \\
\hline
{\footnotesize $h_{0,10,2}$} & $
\omega^{a}_{\mu} \omega^{b}_{\nu} \omega^{c \mu} \omega^{d}_{\rho} \omega^{e}_{\sigma}  \omega^{f \nu} \omega^{g \rho} \omega^{h}_{\lambda} \omega^{i \sigma} \omega^{j \lambda}
$ & $s_{13}s_{26}s_{47} s_{59}s_{8,10}+Z_{10}$ & \chorddiagram{10}{0.35}{1/3,2/6,4/7,5/9,8/10}{} & \textcolor{red}{Full} \\
\hline
{\footnotesize $h_{0,10,3}$} & $
\omega^{a}_{\mu} \omega^{b}_{\nu} \omega^{c \mu} \omega^{d}_{\rho} \omega^{e}_{\sigma}  \omega^{f \nu} \omega^{g}_{\lambda} \omega^{h \rho} \omega^{i \lambda} \omega^{j \sigma}
$ & $s_{13}s_{26}s_{48} s_{5,10}s_{79}+Z_{10}$ & \chorddiagram{10}{0.35}{1/3,2/6,4/8,5/10,7/9}{} & \textcolor{red}{Full} \\
\hline
{\footnotesize $h_{0,10,4}$} & $
\omega^{a}_{\mu} \omega^{b}_{\nu} \omega^{c \mu} \omega^{d}_{\rho} \omega^{e}_{\sigma}  \omega^{f \nu} \omega^{g \sigma} \omega^{h}_{\lambda} \omega^{i \rho} \omega^{j \lambda}
$ & $s_{13}s_{26}s_{49}s_{57}s_{8,10}+Z_{10}$ & \chorddiagram{10}{0.35}{1/3,2/6,4/9,5/7,8/10}{} & \textcolor{red}{Full} \\
\hline
{\footnotesize $h_{0,10,5}$} & $
\omega^{a}_{\mu} \omega^{b}_{\nu} \omega^{c \mu} \omega^{d}_{\rho} \omega^{e}_{\sigma}  \omega^{f}_{\lambda} \omega^{g \nu} \omega^{h \rho} \omega^{i \sigma} \omega^{j \lambda}
$ & $s_{13}s_{27}s_{48} s_{59}s_{6,10}+Z_{10}$ & \chorddiagram{10}{0.35}{1/3,2/7,4/8,5/9,6/10}{} & \textcolor{red}{Full} \\
\hline
\end{longtable}
\endgroup

\begingroup
\setlength{\tabcolsep}{2.5pt}
\setlength{\LTcapwidth}{\textwidth}
\begin{longtable}{|m{0.07\textwidth}|m{0.37\textwidth}|m{0.2\textwidth}|m{0.17\textwidth}|m{0.13\textwidth}|}
\hline
Label & Operator & Amplitude & Chord & HZ \\
\hline\hline
\endfirsthead
\hline
Label & Operator & Amplitude & Chord & HZ \\
\hline\hline
\endhead
\hline
\endfoot
\hline
\caption{Generalized chord diagrams and eight-point contact amplitudes for $92$ independent HZ-compatible $D^2\omega^8$ representatives. There are $79$ \textcolor{red}{Full} directions and $13$ \textcolor{blue}{Completion}.}\label{tab:c28}\\
\endlastfoot
$h_{2,8,1}$ & $D_{\lambda} \omega^a_{\mu} \omega^b_{\nu} \omega^{c\mu} D^{\lambda} \omega^d_{\rho} \omega^{e\nu} \omega^f_{\sigma} \omega^{g\rho} \omega^{h\sigma} + \text{mirror}$ & $s_{13}s_{14}s_{25}s_{47}s_{68}+D_8$ & \chorddiagram{8}{0.35}{1/3,2/5,4/7,6/8}{1/4} + mirror & \textcolor{red}{Full} \\
\hline
$h_{2,8,2}$ & $D_{\lambda} \omega^a_{\mu} \omega^b_{\nu} \omega^{c\mu} \omega^d_{\rho} D^{\lambda} \omega^{e\nu} \omega^f_{\sigma} \omega^{g\rho} \omega^{h\sigma} + \text{mirror}$ & $s_{13}s_{15}s_{25}s_{47}s_{68}+D_8$ & \chorddiagram{8}{0.35}{1/3,2/5,4/7,6/8}{1/5} + mirror & \textcolor{red}{Full} \\
\hline
$h_{2,8,3}$ & $D_{\lambda} \omega^a_{\mu} \omega^b_{\nu} \omega^{c\mu} \omega^d_{\rho} \omega^{e\nu} D^{\lambda} \omega^f_{\sigma} \omega^{g\rho} \omega^{h\sigma} + \text{mirror}$ & $s_{13}s_{16}s_{25}s_{47}s_{68}+D_8$ & \chorddiagram{8}{0.35}{1/3,2/5,4/7,6/8}{1/6} + mirror & \textcolor{red}{Full} \\
\hline
$h_{2,8,4}$ & $D_{\lambda} \omega^a_{\mu} \omega^b_{\nu} \omega^{c\mu} \omega^d_{\rho} \omega^{e\nu} \omega^f_{\sigma} D^{\lambda} \omega^{g\rho} \omega^{h\sigma} + \text{mirror}$ & $s_{13}s_{17}s_{25}s_{47}s_{68}+D_8$ & \chorddiagram{8}{0.35}{1/3,2/5,4/7,6/8}{1/7} + mirror & \textcolor{red}{Full} \\
\hline
$h_{2,8,5}$ & $\omega^a_{\mu} D_{\lambda} \omega^b_{\nu} \omega^{c\mu} D^{\lambda} \omega^d_{\rho} \omega^{e\nu} \omega^f_{\sigma} \omega^{g\rho} \omega^{h\sigma} + \text{mirror}$ & $s_{13}s_{24}s_{25}s_{47}s_{68}+D_8$ & \chorddiagram{8}{0.35}{1/3,2/5,4/7,6/8}{2/4} + mirror & \textcolor{red}{Full} \\
\hline
$h_{2,8,6}$ & $\omega^a_{\mu} D_{\lambda} \omega^b_{\nu} \omega^{c\mu} \omega^d_{\rho} \omega^{e\nu} D^{\lambda} \omega^f_{\sigma} \omega^{g\rho} \omega^{h\sigma} + \text{mirror}$ & $s_{13}s_{25}s_{26}s_{47}s_{68}+D_8$ & \chorddiagram{8}{0.35}{1/3,2/5,4/7,6/8}{2/6} + mirror & \textcolor{red}{Full} \\
\end{longtable}
\endgroup

\begingroup
\small
\setlength{\tabcolsep}{2pt}
\setlength{\LTcapwidth}{\textwidth}
\begin{longtable}{|m{0.07\textwidth}|m{0.37\textwidth}|m{0.2\textwidth}|m{0.17\textwidth}|m{0.13\textwidth}|}
\hline
Label & Operator & Amplitude & Chord & HZ \\
\hline\hline
\endfirsthead
\hline
Label & Operator & Amplitude & Chord & HZ \\
\hline\hline
\endhead
\hline
\endfoot
\hline
\caption{Generalized chord diagrams and six-point contact amplitudes for 35 independent HZ compatible $D^4\omega^6$ representatives. There are 30 \textcolor{red}{Full} directions and 5 \textcolor{blue}{Completion}.}\label{tab:c46}\\
\endlastfoot
$h_{4,6,1}$ & $\omega^{a}_{\mu} \omega^{b}_{\nu} D^{\mu} \omega^{c}_{\rho} D_{\sigma} \omega^{d}_{\lambda} D^{\nu} \omega^{e\rho} D^{\sigma} \omega^{f\lambda} + \text{mirror}$ & $s_{13}s_{25}s_{35}s_{46}^{2}+D_6$ & \chorddiagram{6}{0.35}{3/5,4/6}{1/3,2/5,4/6} + mirror & \textcolor{red}{Full} \\
\hline
$h_{4,6,2}$ & $\omega^{a}_{\mu} \omega^{b}_{\nu} D_{\rho} \omega^{c}_{\sigma} D^{\mu} \omega^{d}_{\lambda} D^{\nu} \omega^{e\rho} D^{\sigma} \omega^{f\lambda}$ & $s_{14}s_{25}s_{35}s_{36}s_{46}+Z_6$ & \chorddiagram{6}{0.35}{4/6}{1/4,2/5,3/5,3/6} & \textcolor{red}{Full} \\
\hline
$h_{4,6,3}$ & $\omega^{a}_{\mu} \omega^{b}_{\nu} D_{\rho} \omega^{c}_{\sigma} D^{\nu} \omega^{d}_{\lambda} D^{\mu} \omega^{e\rho} D^{\sigma} \omega^{f\lambda}$ & $s_{15}s_{24}s_{35}s_{36}s_{46}+Z_6$ & \chorddiagram{6}{0.35}{4/6}{1/5,2/4,3/5,3/6} & \textcolor{red}{Full} \\
\hline
$h_{4,6,4}$ & $\omega^{a}_{\mu} D_{\nu} \omega^{b}_{\rho} \omega^{c\mu} D_{\sigma} \omega^{d}_{\lambda} D^{\nu} \omega^{e\rho} D^{\sigma} \omega^{f\lambda}$ & $s_{13}s_{25}^{2}s_{46}^{2}+Z_6$ & \chorddiagram{6}{0.35}{1/3,2/5,4/6}{2/5,4/6} & \textcolor{red}{Full} \\
\hline
$h_{4,6,5}$ & $\omega^{a}_{\mu} D_{\nu} \omega^{b}_{\rho} \omega^{c}_{\sigma} D^{\mu} \omega^{d}_{\lambda} D^{\nu} \omega^{e\rho} D^{\sigma} \omega^{f\lambda}$ & $s_{14}s_{25}^{2}s_{36}s_{46}+Z_6$ & \chorddiagram{6}{0.35}{2/5,4/6}{1/4,2/5,3/6} & \textcolor{red}{Full} \\
\hline
$h_{4,6,6}$ & $\omega^{a}_{\mu} D_{\nu} \omega^{b}_{\rho} \omega^{c}_{\sigma} D^{\mu} \omega^{d}_{\lambda} D^{\nu} \omega^{e\sigma} D^{\rho} \omega^{f\lambda} + \text{mirror}$ & $s_{14}s_{25}s_{26}s_{35}s_{46}+D_6$ & \chorddiagram{6}{0.35}{3/5,4/6}{1/4,2/5,2/6} + mirror & \textcolor{red}{Full} \\
\end{longtable}
\endgroup

\begingroup
\small
\setlength{\tabcolsep}{2pt}
\setlength{\LTcapwidth}{\textwidth}
\begin{longtable}{|m{0.07\textwidth}|m{0.37\textwidth}|m{0.2\textwidth}|m{0.17\textwidth}|m{0.13\textwidth}|}
\hline
Label & Operator & Amplitude & Chord & HZ \\
\hline\hline
\endfirsthead
\hline
Label & Operator & Amplitude & Chord & HZ \\
\hline\hline
\endhead
\hline
\endfoot
\hline
\caption{Generalized chord diagrams and four-point contact amplitudes for 3 independent HZ-compatible $D^6\omega^4$ representatives. There is 1 \textcolor{red}{Full} directions and 2 \textcolor{blue}{Completion}.}\label{tab:c64}\label{tab:D6omega4-fourpoint}\\
\endlastfoot
$h_{6,4,1}$ &
$\begin{aligned}
&(D_\alpha D_\beta D_\gamma\omega^a_\mu)\,\omega^b_\nu\\
&\quad\times(D^\alpha D^\beta D^\gamma\omega^{c\mu})\,\omega^{d\nu}
\end{aligned}$ &
$s_{13}^{4}s_{24}+Z_4$ &
\chorddiagram[scale=0.75]{4}{0.59}{1/3,2/4}{1/3,1/3,1/3} &
\textcolor{red}{Full} \\
\hline
$h_{6,4,2}$ &
$\begin{aligned}
&(D_\alpha D_\beta\omega^a_\mu)(D^\beta D_\gamma\omega^b_\nu)\\
&\quad\times(D^\alpha D^\gamma\omega^{c\mu})\,\omega^{d\nu}
\end{aligned}$ &
$s_{13}^{3}s_{12}s_{23}+Z_4$ &
\chorddiagram[scale=0.75]{4}{0.59}{1/3,2/4}{1/3,1/2,2/3}
 &
\textcolor{blue}{Completion} \\
\hline
$h_{6,4,3}$ &
$\begin{aligned}
&(D_\alpha\omega^a_\mu)(D_\beta D_\gamma\omega^{b\mu})\\
&\quad\times(D^\alpha D^\beta D^\gamma\omega^c_\nu)\,\omega^{d\nu}+\mathrm{mirror}
\end{aligned}$ &
$s_{12}s_{34}s_{13}s_{23}^{2}+D_4$ &
\chorddiagram[scale=0.75]{4}{0.59}
{1/2,3/4}
{}
{blue:1/3,2/3,2/3}+$\mathrm{mirror}$
 &
\textcolor{blue}{Completion} \\
\end{longtable}
\endgroup

\bibliographystyle{JHEP}
\bibliography{references}
\end{document}